\documentclass[12pt]{article}
\usepackage{amssymb}
\usepackage{amsfonts}
\usepackage{amsmath}
\usepackage[mathscr]{eucal}
\usepackage{amssymb}
\usepackage{amsthm}
\usepackage{mathrsfs}
\usepackage{bm}
\usepackage{graphicx}
\usepackage[T2A]{fontenc}
\usepackage[utf8]{inputenc}
\usepackage{cite}
\usepackage{ulem}

\newcommand{\be}{\begin{equation}}
\newcommand{\ee}{\end{equation}}
\newcommand{\bea}{\begin{eqnarray}}
\newcommand{\eea}{\end{eqnarray}}

\newcommand{\lb}{\label}
\newcommand{\p}[1]{(\ref{#1})}

\newcounter{rown}

\begin{document}

\begin{titlepage}
\vspace*{0.3cm}
\begin{center}

\vspace{0.5cm}

{\LARGE\bf On the BRST formulation of fermionic}

\vspace{0.5cm}

{\LARGE\bf higher spin fields in four dimensions}
\vspace{1.5cm}

{\large\bf I.L.\,Buchbinder$^{1,2}$,\,\, S.A.\,Fedoruk$^1$,\,\,   A.P.\,Isaev$^{1,3}$,\,\,  V.A.\,Krykhtin$^{4}$}

\vspace{1.5cm}

\ $^1${\it Bogoliubov Laboratory of Theoretical Physics,
Joint Institute for Nuclear Research, \\
141980 Dubna, Moscow Region, Russia}, \\
{\tt buchbinder@theor.jinr.ru, fedoruk@theor.jinr.ru, isaevap@theor.jinr.ru}

\vskip 0.4cm

\ $^2${\it Department of Theoretical Physics,
Tomsk State Pedagogical University, \\
634041 Tomsk, Russia}

\vskip 0.4cm

\ $^3${\it Faculty of Physics, Lomonosov Moscow State University,   \\
119991 Moscow, Russia}, \\

\vskip 0.4cm

\ $^4${\it Tomsk Polytechnic University, 634050 Tomsk, Russia}, \\
{\tt krykhtin@tpu.ru}

\end{center}

\vspace{0.6cm}

\nopagebreak

\begin{abstract}
\noindent
We present the Lagrangian formulation for the $4d$ massless and massive fields of higher half-integer spin
in the framefork used BFV-BRST methods.
Fock space is constructed using Weyl spinor operators.
All state vectors employed are described by fields upon which irreducible Lorentz representations are realized.
Gauge Lagrangians have been constructed whose mass shell corresponds exclusively to massless or massive fields of fixed spin (helicity).
In the massive case, a conversion procedure is employed that involves the addition of extra operators and states, as well as the use of St\"{u}ckelberg fields.

\end{abstract}

\vspace{1.0cm}


\phantom{Keywords: }

\newpage

\end{titlepage}

\setcounter{footnote}{0}
\setcounter{equation}{0}

\section{Introduction}

Higher-spin field theory is actively developing vast branch of
modern theoretical and mathematical physics encompassing a number of
more special branches related among themselves. One of such a
branches is related to the description of free and interacting
higher-spin massive fields in flat and (A)dS space of various
dimensions. Lagrangian structure of massless higher spin fields is
significantly confined by gauge symmetry (see e.g., the reviews
\cite{BBS,White,Ponomarev}). In the case of massive higher-spin
fields, such symmetry is absent, and constructing a Lagrangian
formulation becomes a somewhat more complicated task.

Recently, there has been an increased interest in studying the
various massive higher-spin models: partially massless models (see
e.g. \cite{D1,D2,DNW,SV,AG,JLT,
BH1,BKSZ,KZ,KP,Mets,L,BBGG,H,Buchbinder:2026cmo} and references therein),
supersymmetric models (see e.g., the recent works
\cite{GHR,BuchZin,K,BKSZ,BHKP,Z2,BLT,Z3,Z8} and references therein)
\footnote{There exists a fairly extensive body of literature on
supersymmetric massless higher-spin fields, which we do not mention
here since we focus only on massive theories. Some aspects of
masssless theories see e.g. in \cite{Metsaev}, \cite{BKS} and
references therein.}, and interaction vertices for massive
higher-spin fields (see e.g., the recent papers \cite{JLT},
\cite{PorRa,BSZ,BuKT,Mets1,OS,DS,Resh,STs,Z4,Z5,Z6,Z7,Dep} and
references therein).

Examining the above issues makes the development of generic,
effective and appropriate approaches to the study of massive
higher-spin fields a pressing task. One such universal approach in
the theory of higher-spin fields is one based on the BFV
construction \cite{FV,BV,FF,BaFr1,BatF,BaFr2} (see also the book
\cite{HT}), referred to in this context as the BRST approach. In
this paper we will discuss the aspects of BRST approach to
higher-spin field theory, related to  some special features of
Lagrangian description for free massive half-integer spin fields in
four-dimensional Minkowski space.

The BRST approach for deriving Lagrangian description for
higher-spin fields was initiated by works
\cite{PT1,PT2,PT3,BPT,BBPT} and developed in many papers on
higher-spin theories in flat and AdS spaces of various dimensions
(see e.g., \cite{BK,BKL,BGK,BuFIK,BFIK} and references therein).
Originally, the BRST-BFV construction
\cite{FV,BV,FF,BaFr1,BatF,BaFr2} was aimed to get a generic method
to quantize the general gauge theories.  The BRST approach in
higher-spin field theory is not related to quantization; in essence,
it is applying the quantum field theory methods in classical field
theory. Scheme of BRST approach in higher-spin theory consists in
the following: (1) the relations defining the irreducible
representations of the Poincare or (A)dS groups are considered as
the constraints of some unknown yet  gauge theory, (2) these
constraints are used to build nilpotent and Hermitian BRST charge,
(3) in its turn, the BRST charge allows to obtain the equations of
motion and corresponding Lagrangian, (4) the last point is a prove that
the original constrains are the identical consequences of these
equations of motion. Implementing the points mentioned above may, in
each specific case, require resolving a fairly large number of
technical issues. The approach under consideration always leads
automatically to a gauge-invariant formulation, which, in the case
of a massive field theory, implies the presence of St\"{u}ckelberg
fields among the auxiliary fields. Interaction vertices are
interpreted as deformations of the BRST charge that preserve
nilpotency. As a result, the entire scheme turns out to be
completely closed and self-consistent.

A Lagrangian theory of free massive fields of arbitrary higher spin
was proposed by Schwinger \cite{Schw} and independently by Singh and
Hagen \cite{SH1,SH2}, where the problem of auxiliary fields,
that is necessary for a Lagrangian formulation, was solved in a
general form \footnote{The fact that due to various choice of
auxiliary fields the Lagrangian for higher-spin fields is non
uniquely defined  was, it seems, first noted by Rarita and Schwinger
\cite{RSchw}.}. Generalization for the massive higher-spin fields in
the AdS space was given by Zinoviev \cite{ZinAdS}
\footnote{Derivation of massive higher-spin theories by reduction
from massless ones in higher dimensions is considered in \cite{FK}.}.

Lagrange formulation of the integer and half-integer higher-spin
fields in arbitrary dimensions in the framework of BRST approach has
been constructed in details in \cite{BPT,BK,BKP,BKL,BGK}.
In particular the paper \cite{BKP} was
devoted to half-integer fields. Note, that of the relations defying
the irreducible representation of the Poincare or (A)dS groups in
any dimensions is condition of tracelessness. Using this condition
when constructing the BRST charge leads to technical difficulties;
consequently, the condition is sometimes omitted altogether and
instead imposed "by hand" in the final Lagrangian (an approach with
incomplete BRST charge).

It was recently noted in \cite{Buchbinder:2015kca} that in
four-dimensional space there is a remarkable possibility to avoid
using the tracelessness condition altogether by working with
spin-tensor fields\footnote{The spin-tensor fields are characterized
by two-component undotted and dotted indices corresponding to
irreducible representations of the $4d$ Lorentz group, see e.g.
\cite{BuKu}. } instead of fields with vector indices. In this case,
the tracelessness condition is satisfied automatically. In the work
\cite{BFK} we demonstrated that use of such fields essentially
simplifies the BRST construction for massive bosonic fields in
Minkowski space and allows to present the Lagrangian formulation in
clearer form\footnote{Recently it was shown that use of multispinor
formalism in $4d$ essentially simplifies Lagrangian formulation in
Zinoviev's approach as well \cite{Z8}.}. The goal of this work is to
develop a BRST approach to the Lagrangian formulation for
higher-spin fermionic fields in four-dimensional space, using fields
having dotted and undotted two-component spinor indices, such that
the tracelessness condition is satisfied automatically. As we will
see, such an approach includes some non-trivial aspects, however
look very elegant and clear afterwards.

The paper is organized as follows.
In Section 2, we describe irreducible representations of arbitrary spins (helicities) in $4d$ Minkowski space in terms of vectors (states) in a Fock space built on the basis of Weyl spinor creation and annihilation operators. As we will see, applying such an approach significantly simplifies deriving the Lagrangin.
Following a brief discussion of similar construction for massless and massive fields of integer spin, an analogous formalism is presented for the case of half-integer spin. In this case, states are described by two-component Fock space vectors. The conditions specifying the
irreducible representations of a fixed spin (helicity) in Fock space are constructed  in terms of these vectors. A special operator of Hermitian conjugation is introduced, which is essential for deriving a real Lagrangian.

Section 3 is devoted to the construction of a Lagrangian for massless fields of half-integer helicity using the above Fock space. Here, the BRST charge is constructed and the equations of motion and Lagrangian are discussed. An important aspect of the construction is necessity of taking into account a non-linear constraint algebra of the operator constraints to build the BRST charge.

This same property -- the non-linearity of the constraint algebra -- arises in the construction of a Lagrangian description for massive representations with half-integer spin, to which Section 4 is devoted. An important element of the construction in the massive case is the introduction of additional bosonic oscillator operators, which allow us to transition to an equivalent system with a closed constraint algebra. This operation corresponds to the procedure of converting second-class constraints into first-class constraints in Hamiltonian systems with constraints. Due to these operators, the quartet of vectors required to describe states with a non-zero half-integer spin, in the massive case requires extending the Fock space of states, in contrast to the massless case, where each vector corresponds to a single state. Of these four vectors, one serves as the BRST auxiliary vector, while the other three are necessarily present in the Lagrangian for consistent description. Two of the three remaining vectors describe auxiliary states corresponding to the trace and $\gamma$-trace parts in the spin-tensor description. The third remaining vector describes traceless and $\gamma$-traceless physical massive states with half-integer spin $s$, as well as purely gauge St\"{u}ckelberg states with spins $1/2$, $3/2$, ..., $s-1$. The Lagrangian in the massive case is constructed, and the transition to on-shell fields is demonstrated by eliminating the corresponding auxiliary and St\"{u}ckelberg gauge fields.
In Section 5 we summarize the results.

\setcounter{equation}0
\section{The Fock space for the higher-spin fields in $4d$}

As is well known, the standard description of the irreducible half-integer spin or helicity representations of the Poincare group in Minkowski space of various dimensions can be realized in terms of fields with some number of vector and spinor indices. In four dimensions, this description is drastically  simplified since each vector index $\mu$ can be identically converted into pair of undotted and dotted two-component spinor indices $\alpha$ and $\dot{\alpha}$
(see e.g., \cite{BuKu}). As a result, the half-integer spin irreducible representations of the Poincare group are formulated in terms of the fields with two-component undotted and dotted spinor indices of the form $\varphi^{\dot\beta(r)}_{\alpha(s)}(x)=\varphi^{(\dot\beta_1\ldots\dot\beta_r)}_{(\alpha_1\ldots\alpha_s)}(x)$\footnote{
Such fields are also conveniently used to describe integer-spin representations in $4d$ if to put $r=s$ (see e.g. \cite{Buchbinder:2026cmo,BFK}).
As usual, parentheses mean total symmetrization of indices.}. Applying such fields for BRST higher-spin Lagrange description in $4d$ has been initiated by work\cite{Buchbinder:2015kca}. The BRST approach to Lagrangian formulation for the higher spin field models is based on treatment of the conditions which define the irreducible higher field representations in Minkowski or (A)dS spaces as the constraints in some unknown yet Lagrangian theory formulated in appropriate Fock space. The approach allows us to recover the Lagrangian in a universal way using only such constraints.

We will construct the Fock space associated with the fields $\varphi^{\dot\beta(r)}_{\alpha(s)}(x)$.  For this purpose, one introduces the
bosonic creation
$\bar{c}_{\dot{\alpha}},\,\,c^\alpha$ and annihilation $\bar{a}^{\dot{\alpha}},\,\,a_\alpha$ operators
which posses the following nonzero commutation relations
\be
[a_\beta,c^\alpha]=\delta_\beta^\alpha\,,
\qquad
[\bar{a}^{\dot\beta},\bar{c}_{\dot\alpha}]
=\delta^{\dot\beta}_{\dot\alpha}
\ee
and act on vacuum vectors $|0\rangle$ and $\langle0|$, $\langle0|0\rangle=1$ as
\be\lb{ac-vac}
a_\alpha|0\rangle=\bar{a}^{\dot\alpha}|0\rangle=0\,,
\qquad
\langle0|c^\alpha=\langle0|\bar{c}_{\dot\alpha}=0
\,.
\ee
The creation and annihilation operators given above satisfy the standard Hermitian conjugation conditions:
\be
(a_\alpha)^\dagger=\bar{c}_{\dot\alpha}\,,\qquad
(\bar{a}_{\dot\alpha})^\dagger=c_\alpha\,.
\ee
The conjugation rule for vacuum vectors has also the standard form:
$(|0\rangle)^\dagger=\langle0|\,$.

The Fock space of the system under consideration is formed
by ket-vectors
\be\lb{ket-exp}
|\varphi_{s,r}\rangle:=\frac{1}{\sqrt{s!r!}}\,
\varphi_{\alpha(s)}^{\dot\alpha(r)}(x)\ c^{\alpha(s)}\,\bar{c}_{\dot\alpha(r)}|0\rangle
\ee
and   their conjugate bra-vectors
\be
\langle\bar{\varphi}_{r,s}|:= \frac{1}{\sqrt{s!r!}}\,\langle 0|\,\bar{a}^{\dot\alpha(s)}\,a_{\alpha(r)}\ \bar{\varphi}^{\alpha(r)}_{\dot\alpha(s)}(x)\,,
\ee
where we have used the compressed notation:
\be
c^{\alpha(s)}:=c^{\alpha_1}\ldots c^{\alpha_s}\,,
\quad
\bar{c}_{\dot\alpha(s)}:=\bar{c}_{\dot\alpha_1}
\ldots\bar{c}_{\dot\alpha_s}\,,
\qquad
a_{\alpha(s)}:=a_{\alpha_1}\ldots a_{\alpha_s}\,,
\quad
\bar{a}^{\dot\alpha(s)}:=\bar\alpha^{\dot{\alpha}_1}\ldots\bar\alpha^{\dot{\alpha}_s}\,.
\ee
Due to
\be
\langle0|a_{\alpha_1}\ldots a_{\alpha_n}\bar a^{\dot\alpha_1}\ldots \bar a^{\dot\alpha_k}
c^{\beta_1}\ldots c^{\beta_{n_1}}\bar c_{\dot\beta_1}\ldots \bar c_{\dot\beta_{k-1}}|0\rangle={}
\delta_{nn_k}\delta_{kk_1}n!k!\delta_{(\alpha_1}^{\beta_1}\ldots\delta_{\alpha_n)}^{\beta_n}
\delta^{(\dot\alpha_1}_{\dot\beta_1}\ldots\delta^{\dot\alpha_k)}_{\dot\beta_k}
\ee
the norms of states $| \varphi_{s,t}\rangle$ are positive definite:
$\langle\bar{\varphi}_{r_1,s_1}| \varphi_{s,r}\rangle=\delta_{ss_1}\delta_{rr_1}
\bar{\varphi}^{\alpha(s)}_{\dot\alpha(r)}(x)\,\varphi_{\alpha(s)}^{\dot\alpha(r)}(x)$

The space of vectors  $| \varphi_{s,r}\rangle$  with all possible values of  $s$  and  $r$\ is the Fock space adapted to the problem under consideration.  That is, if the vectors $| \varphi_{s,r}\rangle$ form the space $\mathcal{H}_{s,r}$, then the full Fock space is
$\displaystyle \mathcal{F}=\bigoplus\!\!\!{\phantom{\big|}}^{\infty}_{s,r=0}\,\mathcal{H}_{s,r}$,
whose vectors are
\be
|\varphi\rangle=
\sum_{s,r=0}^{\infty}|\varphi_{s,r}\rangle
\,,\qquad \langle\bar{\varphi}|=\sum_{r,s=0}^{\infty}\langle\bar{\varphi}_{r,s}|
\,.
\ee
Formally, we have two types of ``particles'' in such a Fock space: one type with undotted indices and the other one with dotted indices.
The operators
\begin{equation}
N:=c^\alpha a_\alpha\,,
\qquad
\bar{N}:=\bar{c}_{\dot\alpha}\bar{a}^{\dot\alpha}\,,
\qquad N^\dagger=\bar N\,,
\end{equation}
play the role of the ``particle'' number operators in this Fock space:
$$
N| \varphi_{s,r}\rangle=s| \varphi_{s,r}\rangle\,,\qquad
\bar N| \varphi_{s,r}\rangle=r| \varphi_{s,r}\rangle\,.
$$

\subsection{Fock space for integer higher spin fields}

Standard description of the integer spin fields is realised in
terms of vectors $|\varphi_{s}\rangle:=| \varphi_{s,s}\rangle$.
The corresponding Fock space of this system is formed
by ket-vectors
$\displaystyle
|\varphi_{s}\rangle:=\frac{1}{s!}\,\varphi_{\alpha(s)}^{\dot\alpha(s)}(x)\ c^{\alpha(s)}\,\bar{c}_{\dot\alpha(s)}|0\rangle
$
and
their conjugate bra-vectors
$\displaystyle
\langle\bar{\varphi}_s|:= \frac{1}{s!}\,\langle 0|\,\bar{a}^{\dot\alpha(s)}\,a_{\alpha(s)}\ \bar{\varphi}^{\alpha(s)}_{\dot\alpha(s)}(x)\,,
$
which  contain equal number of operators with undotted and dotted indices
and, hence, their component fields  $\varphi_{\alpha(s)}^{\dot\alpha(s)}(x)$ have equal number of
undotted and dotted indices.

The basic on-shell conditions for
the vectors $|\varphi_{s}\rangle$ (or $\langle\bar{\varphi}_{s}|)$ to describe an integer spin (helicity) $s$ field
are formulated in Fock space using the following operators:
\be
\lb{lll}
l_0 := \partial^2=\Box \,,
\qquad
l :=(a\sigma^n\bar{a})\,\partial_n\,,
\qquad
l^{+}:=-(c\sigma^n\bar{c})\,\partial_n\,,
\ee
where
$(a\sigma^n\bar{a})\ := a^\alpha(\sigma^n)_{\alpha\dot\alpha}\bar{a}^{\dot\alpha}
$\,,
$(c\sigma^n\bar{c})\ := c^\alpha(\sigma^n)_{\alpha\dot\alpha}\bar{c}^{\dot\alpha}$\,.
The only non-vanishing commutator  for these operators has the form
\be\lb{l+l=l0}
[l^+,l]\ =\ K\,l_0 \,,
\ee
where
\be\lb{K-def0}
K=N+\bar{N}+2\,.
\ee
The commutation relations of the operators $l_0$, $l$, $l^+$ with operators $N$ and $\bar{N}$  are written as follows:
\be
[l_0,N]=[l_0,\bar{N}]=0 \,,\qquad [l,N]=[l,\bar{N}]=l \,,\qquad [l^+,N]=[l^+,\bar{N}]={}-l^+\,.
\ee

Note that the operators $l_0$, $l$ and $l^+$,
whose non-zero commutator is \p{l+l=l0},
form the three-dimensional Heisenberg algebra in which $K$ looks like a structure constant.
In the case under consideration, however,  the $K$ is not a constant, but an operator.

The Fock space vector $\vert{\varphi}_{s}\rangle$ describes a field with integer spin $s$ and mass ${\sf m}$
if it obeys the on-shell equations
\be
\label{condition-vect}
\big( {l}_0-{\sf m}^2 \big) |\varphi_{s}\rangle=0\,,\qquad
{l}|\varphi_{s}\rangle=0\,.
\ee
In the massless case ${\sf m}=0$, the vector $|\varphi_{s}\rangle$ satisfying equations \p{condition-vect} is defined up to gauge transformations that preserve the mass-shell conditions
\be
\label{tr-vect}
\delta|\varphi_{s}\rangle= l^+ |\xi_{s-1}\rangle.
\ee
Here the vector $|\xi_{s-1}\rangle$ describing the gauge transformation parameters has
the form
\be
\label{la-State}
|\xi_{s-1}\rangle=\frac{1}{(s-1)!}\,
\xi^{\dot{\beta}(s-1)}_{\alpha(s-1)}(x)\,c^{\alpha(s-1)}\,\bar{c}_{\dot{\beta}(s-1)}|0\rangle\,.
\ee

To describe the half-integer spins (helicities) in both the massless and massive cases,
it is necessary to make certain additions to the above-mentioned construction.

\subsection{Fock space for half-integer higher spin fields}

As we will see, it is convenient to describe the half-integer spin (helicity) s fields in terms of a pair of the Fock space vectors $|\varphi^{(+)}_{p+1,p}\rangle$ and $|\varphi^{(-)}_{p,p+1}\rangle$, where $s=p+\frac{1}{2}$ \footnote{We need pair of such vectors to form Dirac-like spin-tensor fields from Weyl-like ones.}. Let us introduce the following operators in addition to \p{lll}:
\be\lb{t-def}
t=i\,a_\alpha\bar{c}_{\dot{\beta}}\,\partial^{\dot\beta\alpha}\,,\qquad
\tilde t=i\,c^\alpha\bar{a}^{\dot\beta}\,\partial_{\alpha\dot\beta}
\ee
These operators are Hermitian, $t^+=t$, ${\tilde t}^+=\tilde t$, satisfy the relations
\be
\tilde tt =l^+l+N(\bar{N}+1)\,l_0
\,,\qquad
t \tilde t=l^+l+(N+1)\bar{N}\,l_0
\ee
and commute with operators \p{lll}:
\be
[t ,l_0]=[t ,l]=[t ,l^+]=0
\,,\qquad
[\tilde t,l_0]=[\tilde t,l]=[\tilde t,l^+]=0\,.
\ee
The following commutators are will also be useful:
\be\lb{t-N}
[t ,N]=-[t ,\bar N]=t
\,,\qquad
[\tilde t,\bar N]=-[\tilde t,N]=\tilde t\,.
\ee

Massive spin  $s=p+\frac{1}{2}$ irreducible representations are described by vectors
$|\varphi^{(+)}_{p+1,p}\rangle$, governed by equations
\be\lb{eq-phi}
\big( {l}_0-{\sf m}^2 \big)\,|\varphi^{(+)}_{p+1,p}\rangle =0\,,
\qquad l \,|\varphi^{(+)}_{p+1,p}\rangle=0\,,
\ee
or by states $|\varphi^{(-)}_{p,p+1}\rangle$, which satisfy equations
\be\lb{eq-chi}
\big( {l}_0-{\sf m}^2 \big)\,|\varphi^{(-)}_{p,p+1}\rangle= 0\,,
\qquad l \,|\varphi^{(-)}_{p,p+1}\rangle=0\,.
\ee
Vectors $|\varphi^{(+)}_{p+1,p}\rangle$ and $|\varphi^{(-)}_{p,p+1}\rangle$ satisfy the decompositions \p{ket-exp}.
Specifically, vector $|\varphi^{(+)}_{p+1,p}\rangle$ contains a spin-tensor field with $p$ dotted spinor indices
and $p$ undotted indices,
as well as one additional undotted index.
The vectors $|\varphi^{(-)}_{p,p+1}\rangle$ contain the fields with one additional dotted index.
Both vectors $|\varphi^{(+)}_{p+1,p}\rangle$ and $|\varphi^{(-)}_{p,p+1}\rangle$  satisfy the equations
\be\lb{S-phi}
S|\varphi^{(+)}_{p+1,p}\rangle=s|\varphi^{(+)}_{p+1,p}\rangle\,,\qquad
S|\varphi^{(-)}_{p,p+1}\rangle=s|\varphi^{(-)}_{p,p+1}\rangle\,,
\ee
where the operator
\be\lb{S-def}
S=\frac12\left(N+\bar N\right)
\ee
plays the role of the spin operator.

To obtain the Lagrangian formulation of massive spin $s$ fields it is necessary to use the Dirac-like fields described by vectors
$|\varphi^{(+)}_{p+1,p}\rangle$ and $|\varphi^{(-)}_{p,p+1}\rangle$ simultaneously.
In this case, the system under consideration is characterized not onli by conditions
\be\lb{eq-l-phi}
l \,|\varphi^{(+)}_{p+1,p}\rangle=0\,,
\qquad l \,|\varphi^{(-)}_{p,p+1}\rangle=0
\ee
but also by equations
\be\lb{eq-t-phi}
t\,|\varphi^{(+)}_{p+1,p}\rangle-i{\sf m}(N+1)\,|\varphi^{(-)}_{p,p+1}\rangle=0\,,
\qquad
\tilde t\,|\varphi^{(-)}_{p,p+1}\rangle+i{\sf m}(\bar{N}+1)\,|\varphi^{(+)}_{p+1,p}\rangle=0\,,
\ee
which can be considered as the natural generalizations of the Dirac equation.
The first equations in \p{eq-phi} and \p{eq-chi} (the Klein-Gordon equations) are a consequence of the equations
\p{eq-l-phi} and \p{eq-t-phi}.

It is important to note that equations \p{eq-t-phi} lead to the following equations for the component fields:
\be\lb{eq-t-phi-comp}
\partial^{(\dot\alpha\beta}\varphi^{(+)}{}^{\dot\alpha(p))}_{\beta\alpha(p)}-
{\sf m}\,\varphi^{(-)}{}^{\dot\alpha(p+1)}_{\alpha(p)}=0\,,\qquad
\partial_{(\alpha\dot\beta}\varphi^{(-)}{}^{\dot\beta\dot\alpha(p)}_{\alpha(p))}+
{\sf m}\,\varphi^{(+)}{}^{\dot\alpha(p)}_{\alpha(p+1)}=0\,.
\ee
At the same time, equations \p{eq-l-phi} serve as transversality conditions for them:
\be\lb{eq-tr-phi-comp}
\partial_{\dot\beta}^{\beta}\varphi^{(+)}{}^{\dot\beta\dot\alpha(p-1)}_{\beta\alpha(p)}=0\,,\qquad
\partial_{\dot\beta}^{\beta}\varphi^{(-)}{}^{\dot\beta\dot\alpha(p)}_{\beta\alpha(p-1)}=0\,.
\ee
Equations \p{eq-t-phi-comp} and \p{eq-tr-phi-comp} combine to form the Dirac-Pauli-Fierz equations
\cite{Dir,Fierz,FierzP}:\footnote{See the use of these equations, for example, in  \cite{IsPod}.}
\be\lb{eq-DPF}
\partial^{\dot\alpha\beta}\varphi^{(+)}{}^{\dot\alpha(p)}_{\beta\alpha(p)}-
{\sf m}\,\varphi^{(-)}{}^{\dot\alpha(p+1)}_{\alpha(p)}=0\,,\qquad
\partial_{\alpha\dot\beta}\varphi^{(-)}{}^{\dot\beta\dot\alpha(p)}_{\alpha(p)}+
{\sf m}\,\varphi^{(+)}{}^{\dot\alpha(p)}_{\alpha(p+1)}=0\,.
\ee

For further consideration, it is convenient to combine these vectors into the following two-component object
($s=p+\frac{1}{2}$):
\be\lb{Phi}
|\Phi_s\rangle =
\left(\!\!
\begin{array}{c}
|\varphi^{(+)}_{p+1,p}\rangle \\  [3pt]
|\varphi^{(-)}_{p,p+1}\rangle \\
\end{array}
\!\!\right)
.
\ee
Indices $(\pm)$ distinguish between these two components.

Upon Hermitian conjugation, we have \footnote{For
$\langle\bar{\varphi}^{(+)}_{p,p+1}|$ and $\langle\bar{\varphi}^{(-)}_{p+1,p}|$,
we use such notations to indicate that vectors $\langle\bar{\varphi}^{(+)}_{p,p+1}|$ and $\langle\bar{\varphi}^{(-)}_{p+1,p}|$
are conjugate to vectors $|\varphi^{(+)}_{p+1,p}\rangle\big)$ and $|\varphi^{(-)}_{p,p+1}\rangle$, respectively.
This is indicated by the matching indices $(+)$ and $(-)$ in the mutually conjugate pairs.}
\be
\big(|\varphi^{(+)}_{p+1,p}\rangle\big)^+=\langle\bar{\varphi}^{(+)}_{p,p+1}|\,, \qquad
\big(|\varphi^{(-)}_{p,p+1}\rangle\big)^+=\langle\bar{\varphi}^{(-)}_{p+1,p}|
\ee
However, we define the Hermitian conjugate of the two-component vector $\langle\bar{\Phi}_s|$ not as
the two-vector
$$
|\Phi_s\rangle^+=\Big(\langle\bar{\varphi}^{(+)}_{p,p+1}|, \langle\bar{\varphi}^{(-)}_{p+1,p}|\Big)\,,
$$
but as the vector with the components
transposed as in the vector $|\Phi_s\rangle^+$.\footnote{This definition is analogous to that of the Dirac-conjugate
four-component spinor $\bar\psi=\psi^\dagger\gamma_0$,
which involves in the $ISO(1,3)$ feature the  $(4{\times}4)$-matrix $\gamma_0$ that is anti-diagonal in the Weyl representation
and permuting the Weyl components of $\psi^\dagger$.}
That is, the Hermitian conjugate of the vector $|\Phi_s\rangle$ is
\be\lb{bPhi}
\langle\bar{\Phi}_s|=|\Phi_s\rangle^\dagger=|\Phi_s\rangle^+\gamma_0\,,
\ee
where the $(2{\times}2)$-matrix $\gamma_0$ has the form:
\be\lb{gamma0}
\gamma_0=\left(
              \begin{array}{cc}
                0 & 1 \\
                1 & 0 \\
              \end{array}
            \right)
.
\ee
The explicit form of the vector $\langle\bar{\Phi}_s|$ is as follows:
\be\lb{bPhi-ex}
\langle\bar{\Phi}_s|=
\Big(
\langle\bar{\varphi}^{(-)}_{p+1,p}| , \langle\bar{\varphi}^{(+)}_{p,p+1}|
\Big)\,.
\ee
It is precisely this Hermitian-conjugate bra-vector $\langle\bar{\Phi}_s|$ that
determines the norm of vector $|\Phi_s\rangle$, which has the form:
\be\lb{norm-Phi}
\||\Phi_s\rangle\|=\langle\bar{\Phi}_s|\Phi_s\rangle \,.
\ee

Note that ${}^+$-conjugation and ${}^\dagger$-conjugation differ only for two-component vector objects or for the
$(2{\times}2)$-matrices. Since such matrices will be used below, we define ${}^\dagger$-conjugation for them.
In effect, we make efficient use of two-dimensional Lorentz spinors, in which the Weyl spinors corresponding to four dimensions are encoded.

Let us consider an arbitrary matrix $R$ acting on two-component vector objects \p{Phi}.
As stated above, $\big(\langle\bar{\Phi}_s|R|\Phi_s\rangle\big)^\dagger=\big(\langle\bar{\Phi}_s|R|\Phi_s\rangle\big)^+$.
On the one hand, we have $\big(\langle\bar{\Phi}_s|R|\Phi_s\rangle\big)^\dagger=\langle\bar{\Phi}_s|R^{\,\dagger}|\Phi_s\rangle$.
On the other hand, $\big(\langle\bar{\Phi}_s|R|\Phi_s\rangle\big)^+=
\big(|\Phi_s\rangle^+\gamma_0 R|\Phi_s\rangle\big)^+=
\langle\bar{\Phi}_s|\gamma_0 R^{\,+}\gamma_0 |\Phi_s\rangle$ holds.
As a result, we obtain a rule for finding the ${}^\dagger$-conjugate of the matrix quantity $R$:
\be\lb{conj-m}
R^{\,\dagger}=\gamma_0 R^{\,+}\gamma_0\,.
\ee
Namely this Hermitian conjugation is fundamental in the construction of the BRST charge, which will have a $(2{\times}2)$-matrix form
and will act in the two-dimensional space of objects \p{Phi}.

In this two-dimensional space, we define the operators
\be\lb{L-def}
L_{\sf m} =
\begin{pmatrix} l_0{-}{\sf m}^2 & 0 \\ 0 & l_0{-}{\sf m}^2 \end{pmatrix}\,,\qquad
L=
\begin{pmatrix} l & 0 \\ 0 & l \end{pmatrix}\,,\qquad
L^+ =
\begin{pmatrix} l^+ & 0 \\ 0 & l^+ \end{pmatrix}\,,
\ee
which are a two-dimensional generalization of operators \p{lll}.
Upon conjugation \p{conj-m}, the following holds:
$L_{\sf m}{}^\dagger =L_{\sf m}$, $L^{\,\dagger} =L^+$.
The algebra of operators \p{L-def} has the form:
\be\lb{L-alg}
[L^+,L]= \mathcal{K}(L_{\sf m}+{\sf m}^2)\,,\qquad
[L_{\sf m},L]=
[L_{\sf m},L^+]=0\,,
\ee
where matrix
\be\lb{K-def}
\mathcal{K}=
\begin{pmatrix} K & 0 \\ 0 & K \end{pmatrix}
=  \mathcal{K}^{\,\dagger}
\ee
is counterpart of \p{K-def0}.
It should be emphasized that the presence of ${-}{\sf m}^2$ in the operator $L_m$ is essintial,
since it is precisely this operator that appears in the mass-shell condition \p{eq-phi} and \p{eq-chi}.
The shift leading to the operator $L_{\sf m}+{\sf m}^2$ completely eliminates the mass ${\sf m}$
and reduces the system to the massless one.

As noted above, algebra \p{L-alg} can be viewed as the Heisenberg algebra
in which $L_{\sf m}$ and ${\sf m}^2$ play the role of central charges,
while the operator $\mathcal{K}$ can be interpreted as a "structure constant".

In terms of the two-component vector \p{Phi}, the equations \p{eq-l-phi} take the form:
\be\lb{L-eq}
L\, |\Phi_s\rangle=0\,.
\ee
Furthermore, the equations \p{S-phi} can be rewritten in matrix form:
\be\lb{cS-Phi}
\mathcal{S}\, |\Phi_s\rangle = s\, |\Phi_s\rangle\,,
\ee
where the matrix
\be\lb{cS-def}
\mathcal{S}=
\begin{pmatrix} S & 0 \\ 0 & S \end{pmatrix}
=  \mathcal{S}^{\,\dagger}
\ee
with non-zero components $S$, defined in \p{S-def}, is the matrix spin operator.
The commutators of operator \p{cS-def} with operators \p{L-def} are proportional to these operators:
\be\lb{L-S-alg}
[\mathcal{S},L_{\sf m}]=0\,,\qquad
[\mathcal{S},L]={} -L\,,\qquad
[\mathcal{S},L^+]=L^+\,.
\ee

Now let us express the equations \p{eq-t-phi} in terms of the vector \p{Phi}.
In terms of two-component vector $|\Phi_s\rangle$, the equations \p{eq-t-phi} are represented as follows:
\be\lb{Tm-eq}
T_{\sf m}\, |\Phi_s\rangle=0\,,
\ee
where the operator $T_{\sf m}$ has the form:
\be\lb{Tm-def}
T_{\sf m}
\ =\
\sigma
\begin{pmatrix}
i{\sf m}(\bar{N}{+}1) & \tilde t \\
t & -i{\sf m} (N{+}1)
\end{pmatrix}
\,.
\ee
Scalar operator $\sigma$ present in \p{Tm-def} is Hermitian, $\sigma=\sigma^+$, and
satisfies the following condition:
\be\lb{sig-2}
\sigma^2=1\,.
\ee
The operator $\sigma$ is an analogue of the Klein  operators used in
\cite{Fradkin-Vasiliev:1988,Vasiliev:1999ba} to describe higher-spin algebras.

For what follows, it is convenient to assume that the operator $\sigma$ commutes with all bosonic operators and anticommutes with all fermionic operators that will be introduced below. In particular, this operator must anticommute with the ghost operators that are part of the BRST charge.
In fact, we have included  $\sigma$ in expression \p{Tm-def} for the operator $T_{\sf m}$,
to subsequently treat it as an odd operator.
The operator $T_{\sf m}$  is ${}^\dagger$-Hermitian, $T_{\sf m}{}^\dagger=T_{\sf m}$, and satisfies the following relation:
\be\lb{Tm-alg-1}
T_{\sf m}^2=
L^+L +\mathcal{M}L_{\sf m}+{\sf m}\mathcal{R}\,,
\ee
where
\be\lb{M-def}
\mathcal{M}=
\begin{pmatrix} N(\bar{N}{+}1) & 0 \\ 0 & (N{+}1)\bar{N} \end{pmatrix}
=\mathcal{M}^{\,\dagger}
\ee
and the last matrix in \p{Tm-alg-1} has the form:
\be\lb{R-def1}
\mathcal{R}=
\begin{pmatrix}
{\sf m}(\bar{N}{+}1) & -i\tilde t \\
-i t & -{\sf m}(N{+}1) \end{pmatrix}
\begin{pmatrix}
N{-}\bar{N}{-}1 & 0 \\
0 & N{-}\bar{N}{+}1 \end{pmatrix}\,.
\ee
If matrices
\be\lb{NbN-def}
\mathcal{N}=
\begin{pmatrix}
N & 0 \\ 0 & N \end{pmatrix}
\,,\qquad
\bar{\mathcal{N}}=
\begin{pmatrix}
\bar N & 0 \\ 0 & \bar N \end{pmatrix}
\,,\qquad \mathcal{N}^{\,\dagger}=\bar{\mathcal{N}}
\ee
are used, then the operator \p{R-def1} can be represented as
\be\lb{R-def}
\mathcal{R}=
-i\sigma T_{\sf m}\hat\gamma\,\mathcal{U}\,,
\ee
where
\be\lb{gamma-hat}
\hat\gamma=\left(
              \begin{array}{cc}
                1 & 0 \\
                0 & -1 \\
              \end{array}
            \right)
={}-\hat\gamma^\dagger
\ee
and
\be\lb{U-defi}
\mathcal{U}\ =\
\mathcal{N}-\bar{\mathcal{N}}-\hat\gamma \,,\qquad
\mathcal{U}^\dagger={}-\mathcal{U}\,.
\ee
We point out that in the space of vectors $|\Phi_s\rangle$ of the form \p{Phi}, the operator $\mathcal{R}$ is equal to zero since
\be\lb{U-Phi-0}
\mathcal{U}\,|\Phi_s\rangle=0\,,\qquad \langle\bar\Phi_s|\,\mathcal{U}=0\,.
\ee
Consequently, on the vectors $|\Phi_s\rangle$ \p{Phi}, the operator \p{Tm-def} satisfies the relation:
\be\lb{Tm-alg}
\frac12\left\{T_{\sf m},T_{\sf m}\right\}=T_{\sf m}^2=
L^+L +\mathcal{M}L_{\sf m}\,,
\ee

The presence of the anticommutator in the defining relation \p{Tm-alg} allows us to treat
the operator $T_{\sf m}$ as an odd operator.
Furthermore, the operator \p{Tm-def} can be expressed in the form
\be\lb{Tm-ps}
T_{\sf m}
\ =\
\sigma
\big( t^a \psi_a + \mu\hat\psi
\big)
\,,
\ee
where $t^0=\frac12\,(\tilde t-t)$, $t^1=\frac12\,(\tilde t+t)$, $a=0,1$,
\be\lb{mu-def}
\mu=
\begin{pmatrix} {\sf m}(\bar{N}{+}1) & 0 \\ 0 & {\sf m} (N{+}1) \end{pmatrix}
\,,
\ee
and $\psi_a$, $\hat\psi$ are realized by the $(2\times 2)$
$\gamma$-matrices:
\be\lb{psi-def}
\psi_a=\hat\gamma\gamma_a\,,\qquad \hat\psi=i\hat\gamma\,,\qquad\hat\gamma=\gamma_0\gamma_1\,.
\ee
In the Weyl representation, these two-dimensional $\gamma$-matrices are
defined by \p{gamma0} and
\footnote{In a certain sense, the $(2\times 2)$ matrix $\hat\gamma$
is analogous to the $(4\times 4)$ matrix $\gamma_5$ in the procedure for deriving the Dirac equation
from the quantization of spin-particle models in pseudoclassical mechanics (see e.g., \cite{Casalbuoni}).}
\be\lb{gamma-a}
\gamma_1=\left(
              \begin{array}{cc}
                0 & 1 \\
                -1 & 0 \\
              \end{array}
            \right)
.
\ee
From \p{Tm-ps}, we see that the operator $T_{\sf m}$ is analogous to the odd operator
in the description of half-integer spins within the framework of pseudoclassical mechanics.
Since we have expressed the odd operators $\psi_a$ and $\hat\psi$ in terms of two-dimensional even gamma matrices
as in \p{psi-def}, we account for the odd nature of operatorr $T_{\sf m}$ by introducing the operator $\sigma$.

Operator $T_{\sf m}$ has the following commutation relations with operators \p{L-def}:
\be\lb{TL-com}
[T_{\sf m},L_{\sf m}]=0\,,
\qquad
[T_{\sf m},L]={}-i{\sf m}\sigma \hat\gamma L\,,
\qquad
[T_{\sf m},L^+]={}i{\sf m}\sigma \hat\gamma L^+
\ee
and commutes with \p{K-def}, \p{M-def}:
\be
[T_{\sf m},\mathcal{K}]=[T_{\sf m},\mathcal{M}]=0\,.
\ee
Note that matrices \p{K-def} and \p{M-def} satisfy the following commutation relations with operators \p{L-def}:
\be
[\mathcal{K},L_{\sf m}]=0\,,\qquad
[\mathcal{K},L]=-2L\,,
\qquad
[\mathcal{K},L^+]=2L^+\,,
\ee
\be
[\mathcal{M}, L_{\sf m}]=0\,,\qquad
[\mathcal{M},L]=-\mathcal{K}L\,,
\qquad
[\mathcal{M},L^+]=L^+\mathcal{K}\,.
\ee
We point out that the superalgebra, defined by the relations \p{L-alg}, \p{Tm-alg} and \p{TL-com},
is an $\mathcal{N}=1$ supersymmetric generalization of the Heisenberg algebra  \p{L-alg}.
However, this superalgebra is nonlinear due to the term $L^+L$ on the right-hand side of the anticommutator \p{Tm-alg}.

In the massless case, the equations \p{eq-t-phi} simplify drastically.
The defining equations take the form
\be\lb{eq-phi-0}
t\,|\varphi^{(+)}_{p+1,p}\rangle=0\,,\quad l \,|\varphi^{(+)}_{p+1,p}\rangle=0 \qquad \mbox{and}\qquad
\tilde t\,|\varphi^{(-)}_{p,p+1}\rangle=0\,,\quad l \,|\varphi^{(-)}_{p,p+1}\rangle=0\,.
\ee
Vectors $|\varphi^{(+)}_{p+1,p}\rangle$ and $|\varphi^{(-)}_{p,p+1}\rangle$ describe massless fields with helicities $\lambda={}\pm s$
respectively,
where $s=p+\frac{1}{2}$.
In terms of the two-component vector \p{Phi}, the equations \p{eq-phi-0} are rewritten as follows:
\be\lb{eqs-Phi}
T_{\sf{0}}\, |\Phi_s\rangle=0\,,\qquad L\, |\Phi_s\rangle=0\,,
\ee
where the operator $T_{0}$ has the form:
\be\lb{T0-def}
T_{\sf{0}}:=T_{\sf m =0}
=
\sigma\begin{pmatrix} 0 & \tilde t \\ t & 0 \end{pmatrix}
\,.
\ee

In the massless case, the non-zero (anti)commutators in \p{Tm-alg}, \p{L-alg} are as follows:
\be
\label{T0^2}
T_{\sf{0}}^2=L^+L+\mathcal{M}L_0\,,\qquad
[L^+,L]= \mathcal{K}L_0\,.
\ee
Therefore, in the massless case, the vectors $|\Phi_s\rangle$, $s>\frac{1}{2}$,
satisfying equations \p{eqs-Phi}, are defined up to a gauge transformation
\be\lb{gauge-sym}
\delta|\Phi_s\rangle=L^+|\Xi_{s-1}\rangle\,,
\ee
where parameter $|\Xi_{s-1}\rangle$ is a vector of the same Grassmann parity as
vector $|\Phi_s\rangle$, subject to conditions
\be\lb{eqs-Xi}
T_{\sf{0}}\, |\Xi_{s-1}\rangle=0\,,\qquad L\, |\Xi_{s-1}\rangle=0
\ee
and has the form:
\be\lb{Xi-2}
|\Xi_{s-1}\rangle=\left(\!\!
\begin{array}{c}
|\xi^{(+)}_{p,p-1}\rangle \\  [3pt]
|\xi^{(-)}_{p-1,p}\rangle \\
\end{array}
\!\!\right)
.
\ee

Note that the right-hand side of the first relation in \eqref{T0^2} can be written in the form:
\be\lb{T2-0}
T_{\sf{0}}^2=\frac12\,\{L,L^+\} + \left(\mathcal{M}+\frac12\,\mathcal{K}\right)L_0\,.
\ee
It is precisely this representation of the right-hand side in \p{T2-0} that will be convenient for constructing the BRST charge.

\setcounter{equation}{0}

\section{Massless half-integer higher-spin field Lagrangian\\ formulation in $4d$
}

We now turn to the construction of
the BRST Lagrangian description for half-integer spin field theories
whose mass shells were described in the previous section.
Let us begin with the massless case.

\subsection{Extended Fock space}
The mass shell of the theory under consideration was reformulated the Fock space, spanned by the oscillators $\bar{c}_{\dot{\alpha}}$, $c^\alpha$, $\bar{a}^{\dot{\alpha}}$, $a_\alpha$. Now, following the BFV prescription \cite{FV,BV,FF}, we extend this Fock space by the ghosts.

The above mass shell is defined by the conditions (constraints) \p{eqs-Phi}.
Closing the algebra \p{T0^2} of the operators appearing in them leads
to the following (full) set of operators:
\be
\label{op0}
T_{\sf{0}}\,,\quad L_0\,,\quad L\,,\quad L^+\,.
\ee
Inclusion of the last operator $L^+$ in this set is also necessitated
by the need for a set of operators (couplings)
that is closed under Hermitian conjugation,
as well as by the presence of this operator in the gauge transformations \p{gauge-sym}.

For each operator in \p{op0}, we introduce ghost coordinate operators  $q_{0}$, $\eta_{0}$, $\eta$, ${\eta}^{+}$ and the
corresponding ghost momentum operators $p_{0}$, $\mathcal{P}_{0}$, $\mathcal{P}^{+}$,
$\mathcal{P}$. The ghosts $q_{0}$, $\eta_{0}$, $p_{0}$ and $\mathcal{P}_{0}$ are
Hermitian, $q^{+}_{0}=q_{0}$, $\eta^{+}_{0}=\eta_{0}$, $p^{+}_{0}=p_{0}$,
$\mathcal{P}^{+}_{0}=\mathcal{P}_{0}$, but at the same time
$(\eta)^{+}={\eta}^{+}$, $(\mathcal{P})^{+}=\mathcal{P}^{+}$.
The operators $q_{0}$ and $p_{0}$ are even, whereas the operators $\eta_{0}$, $\eta$, ${\eta}^{+}$ and $\mathcal{P}_{0}$, $\mathcal{P}^{+}$, $\mathcal{P}$ are odd.
The only nonzero (anti)commutators for the ghost operators have the form
\be
[q_0,p_0]=i\,,\qquad
\{\eta,\mathcal{P}^+\}
 \ = \ \{\mathcal{P}, \eta^+\}
 \ = \ \{\eta_0,\mathcal{P}_0\}
 \ = \ 1.
\label{ghosts}
\ee
The ghost operators are characterized by the
following ghost numbers:
$gh(q_0)= gh(\eta_0)= gh(\eta)=gh(\eta^+)=1$,
$gh(p_0)=gh(\mathcal{P}_0)=gh(\mathcal{P})=gh(\mathcal{P}^+)=-1$. The ghost
numbers for other operators are zero.

Let us emphasize an important aspect of the construction:
in the considered BFV-BRST scheme for formulating the Lagrangian theory,
the parity of the ghost variables coincides with the parity of the constraints.
Therefore, the only operator constraint $T_0$ is treated as odd.
In our construction, it is postulated that the operator $T_0$ anticommutes with all odd ghost variables:
\be
\{T_0,\eta_0\}=\{T_0,\eta\}=\{T_0,\eta^+\}=\{T_0,\mathcal{P}_0\}=\{T_0,\mathcal{P}\}=\{T_0,\mathcal{P}^+\}=0\,
\ee
and commutes with all other operators in this section.

The extended vacuum $|0\rangle$ is defined, besides \p{ac-vac}, by
the conditions
\be \lb{ghost-vac}
p_0|0\rangle \, = \, \mathcal{P}_0|0\rangle \, = \, \mathcal{P}|0\rangle \, = \, \eta|0\rangle \, = \, 0 \,,\qquad
\langle 0|\,p_0  \, = \, \langle 0|\,\mathcal{P}_0  \, = \, \langle 0|\,\mathcal{P}^+  \, = \, \langle 0|\,\eta^+  \, = \, 0\,.
\ee
Note that ghost variables appear asymmetrically in the definition of the vacuum \p{ghost-vac}.
Precisely this definition of the vacuum and the extended Fock space involving ghost variables is crucial
for obtaining a correct consistent Lagrangian formulation with a gauge symmetry similar to \p{gauge-sym}.

In the BFV-BRST formulation, gauge theories are described by vectors in the extended Fock space
which have zero ghost number. In the case under consideration,
the most general form for these vectors looks like
\be \label{Psi-s}
|\Psi_s\rangle\,=\,|\Phi_s\rangle \,+\, \eta_0\mathcal{P}^+|\mathcal{Z}_{s-1}\rangle
\,+\,\eta^+\mathcal{P}^+|\mathcal{X}_{s-2}\rangle
\,+\,q_0\mathcal{P}^+\sigma|\mathcal{V}_{s-1}\rangle \,,
\ee
where the initial (unexpanded) Fock space
vectors $|\Phi_s\rangle$, $|\mathcal{Z}_{s-1}\rangle$, $|\mathcal{X}_{s-2}\rangle$ and
$|\mathcal{V}_{s-1}\rangle$ are the two-component ket-vectors.
The form of the two-component vector $|\Phi_s\rangle$ is given in \p{Phi},
whereas the other three vectors have the following decomposition ($s=p+\frac{1}{2}$):
\be\lb{2-vect}
|\mathcal{Z}_{s-1}\rangle =
\left(\!\!
\begin{array}{c}
|\zeta^{(+)}_{p,p-1}\rangle \\  [3pt]
|\zeta^{(-)}_{p-1,p}\rangle \\
\end{array}
\!\!\right)
,\qquad
|\mathcal{X}_{s-2}\rangle =
\left(\!\!
\begin{array}{c}
|\chi^{(+)}_{p-1,p-2}\rangle \\  [3pt]
|\chi^{(-)}_{p-2,p-1}\rangle \\
\end{array}
\!\!\right)
,\qquad
|\mathcal{V}_{s-1}\rangle =
\left(\!\!
\begin{array}{c}
|v^{(-)}_{p,p-1}\rangle \\  [3pt]
|v^{(+)}_{p-1,p}\rangle \\
\end{array}
\!\!\right)
\ee
All component vectors $|\zeta^{(+)}_{p,p-1}\rangle$, $|\zeta^{(-)}_{p-1,p}\rangle$,
$|\chi^{(+)}_{p-1,p-2}\rangle$ and the others have the same form as in \p{ket-exp}.
Note that in vector $|\mathcal{V}_{s-1}\rangle$, the indices $(\pm)$, which effectively determine parity,
differ from those in vectors $|\Phi_s\rangle$, $|\mathcal{Z}_{s-1}\rangle$ and $|\mathcal{X}_{s-2}\rangle$.
This is due to the fact that, in the expansion \p{Psi-s}, the ghost variable $q_0$ associated with this vector has
a different parity than the other ghosts in this expression.
Also, for this purpose, $\sigma$ is present in the decomposition \p{Psi-s},
which ensures that all vectors in this decomposition have the same parity.

The conjugate extended vector
\be \label{bPsi-s}
\langle\bar\Psi_s|\,=\,
\langle\bar\Phi_s| \,+\,
\langle\bar{\mathcal{Z}}_{s-1}|\mathcal{P}\eta_0 \,+\,
\langle\bar{\mathcal{X}}_{s-2}|\mathcal{P}\eta\,+\,
\langle\bar{\mathcal{V}}_{s-1}|\sigma \mathcal{P}q_0 \,,
\ee
contains four two-component vectors $\langle\bar\Phi_s|$, $\langle\bar{\mathcal{Z}}_{s-1}|$,
$\langle\bar{\mathcal{X}}_{s-2}|$ and $\langle\bar{\mathcal{V}}_{s-1}|$.
The explicit form of vector $\langle\bar{\Phi}_s|$ is presented in \p{bPhi-ex}, whereas
\be\lb{b2-vect}
\begin{array}{l}
\langle\bar{\mathcal{Z}}_{s-1}|=\Big(\langle\bar{\zeta}^{(-)}_{p,p-1}| , \langle\bar{\zeta}^{(+)}_{p-1,p}|\Big),\qquad
\langle\bar{\mathcal{X}}_{s-2}|=\Big(\langle\bar{\chi}^{(-)}_{p-1,p-2}| , \langle\bar{\chi}^{(+)}_{p-2,p-1}|\Big),\\ [7pt]
\langle\bar{\mathcal{V}}_{s-1}|=\Big(\langle\bar{v}^{(+)}_{p,p-1}| , \langle\bar{v}^{(-)}_{p-1,p}|\Big).
\end{array}
\ee

As a result, we arrive at a quartet of two-component vectors $|\Phi_{s}\rangle$,
$|\mathcal{Z}_{s-1}\rangle$, $|\mathcal{X}_{s-2}\rangle$, $|\mathcal{V}_{s-1}\rangle$ and their
conjugate two-component vectors $\langle\bar{\Phi}_{s}|$,
$\langle\bar{\mathcal{Z}}_{s-1}|$, $\langle\bar{\mathcal{X}}_{s-2}|$, $\langle\bar{\mathcal{V}}_{s-1}|$
in the Fock space corresponding to the oscillators
$\bar{c}_{\dot{\alpha}}$, $c^\alpha$, $\bar{a}^{\dot{\alpha}}$.
Here we see that the massless case of half-integer spins under consideration differs from the massless case of integer spins.
First, unlike the case of integer spins (helicities), where a triplet of vectors is used in the BRST description,
a quartet of fields must be employed for half-integer spins.
The additional fields are described by the vector $|\mathcal{V}_{s-1}\rangle$.
Second, in the description of half-integer spins (helicities), all vectors in the quartet are two-component,
in contrast to the integer-spin case, where the triplet vectors are single-component.

The matrix spin operator \p{cS-def}, defined in the initial Fock space, is generalized to the extended Fock space as follows
 \be\lb{cS1-def}
\mathbf{S}=\mathcal{S}+\eta^+ \mathcal{P} + \mathcal{P}^+\eta\,.
\ee
It is evident that this operator is Hermitian with respect to ${}^\dagger$-conjugation \p{conj-m},
$\mathbf{S}^\dagger=\mathbf{S}$.
Since
$$
\mathcal{S}|\Phi_s\rangle = s |\Phi_s\rangle\,,\quad
\mathcal{S}|\mathcal{Z}_{s-1}\rangle=(s-1)|\mathcal{Z}_{s-1}\rangle\,,\quad
\mathcal{S}|\mathcal{X}_{s-2}\rangle=(s-2)|\mathcal{X}_{s-2}\rangle\,,\quad
\mathcal{S}|\mathcal{V}_{s-1}\rangle\rangle=(s-1)|\mathcal{V}_{s-1}\rangle\,,
$$
vectors \p{Psi-s} and \p{bPsi-s} are defined such that they are eigenvectors of this operator:
\be\lb{cS-Phi}
\mathbf{S}\, |\Psi_s\rangle = s\, |\Psi_s\rangle\,,\qquad
\langle\bar\Psi_s|\,\mathbf{S} = s\, \langle\bar\Psi_s|\,.
\ee

Note that all component vectors in expansions
\p{Psi-s} and \p{bPsi-s}
satisfy conditions \p{U-Phi-0}.
Therefore, the vectors $|\Psi_s\rangle$ and $\langle\bar\Psi_s|$ also satisfy the same conditions:
\be\lb{U-Psi-0}
\mathcal{U}\,|\Psi_s\rangle=0\,,\qquad \langle\bar\Psi_s|\,\mathcal{U}=0\,.
\ee

\subsection{BRST charge and equations of motion}

Derivation of the gauge invariant Lagrangian formulation for  higher spin fields within the BFV-BRST framework approach is based on the use of a nilpotent Hermitian BRST charge. In the case under consideration, such an operator is associated with a system of constraint operators \p{op0} satisfying the nonlinear algebra
\p{L-alg}, \p{Tm-alg} and \p{TL-com} which leads to a definite problem in finding terms that are nonlinear in the ghost operators. \footnote{There exists the generic procedure to construct the BRST charge for constraint algebras with non-trivial structure functions \cite{BaFr1}, \cite{BaFr2} and special approaches for properly nonlinear algebras (see e.g., \cite{BuLa,IKO,IKO-2} and references therein).} The guiding idea is nilpotency and Hermiticity.
After some fairly direct calculations, we arrive at the following BRST charge:
\begin{eqnarray}
Q
&=&
q_0T_0+\eta_0L_0+\eta^+L +\eta L^+
\nonumber
\\[4pt]
&&
{}+\,\left( \mathcal{K}\eta^+\eta - \mathcal{M} q_0^2\right)\mathcal{P}_0
\,-\, \frac12\,q_0^2\left( L\mathcal{P}^+  + L^+\mathcal{P} \right)
\nonumber
\\[4pt]
&&{}
-\frac12\, \mathcal{K} q_0^2\left(\eta^+ \mathcal{P} + \mathcal{P}^+ \eta \right)\mathcal{P}_0
\,+\,\frac14\, \mathcal{K}q_0^4\mathcal{P}^+\mathcal{P}\mathcal{P}_0
\label{BRST}
\end{eqnarray}
One can check that the BRST charge \eqref{BRST} is nilpotent:
\be\lb{Q2}
Q^2=0\,,
\ee
Hermitian with respect to ${}^\dagger$-conjugation \p{conj-m}:
\be\lb{Q+Q}
Q^\dagger=Q\,,
\ee
and commutes with the spin operator \p{cS1-def}:
\be\lb{cS1-Q}
[Q,\mathbf{S}]=0\,.
\ee
In the case under consideration,  the charge $Q$ contains the term $-\frac12\,q_0^2\left( L\mathcal{P}^+  + L^+\mathcal{P} \right)$
that looks like a standard term for a linear Lie algebra, but
in which the operators $L$ and $L^+$ play the role of structure constants.
Besides, from expression \p{BRST}, we see that the BRST charge for massless fields of half-integer helicities has rank 3.
This differs from the case of massless fields of integer helicities, which was described by a rank-1 BRST charge
(see e.g., \cite{BFK}).

According to the general principle of the the BRST approach to higher spin field theory, the system dynamics is ruled by the equation
\be\lb{Q-eq}
Q|\Psi_s\rangle=0\,,
\ee
which,  due to the nilpotency condition \p{Q2}, is invariant under the gauge transformations:
\be\lb{gau-tr-brst}
\delta|\Psi_s\rangle=Q|\Lambda_s\rangle\,.
\ee
Since the system under consideration is described by a vector $|\Psi_s\rangle$ with zero ghost number,
the gauge vector $|\Lambda_s\rangle$ should have the ghost number $-1$.
This means that the general expression for this vector can be written in the form
\be
|\Lambda_s\rangle=\mathcal{P}^+|\Xi_{s-1}\rangle\,,
\ee
where the two-vector $|\Xi_{s-1}\rangle$ is defined in \p{Xi-2}.

Being rewritten in terms of the initial Fock space, the equation of motion \p{Q-eq} constitutes the following independent component equations:
\begin{eqnarray}
\label{E0}
&&
T_0|\Phi_{s}\rangle +L^+\sigma|\mathcal{V}_{s-1}\rangle =0\,,
\\ [6pt]
\label{E4}
&&
T_0|\mathcal{X}_{s-2}\rangle+L\sigma|\mathcal{V}_{s-1}\rangle=0\,,
\\ [6pt]
\label{E2}
&&
L|\Phi_{s}\rangle+\mathcal{K}|\mathcal{Z}_{s-1}\rangle-L^+|\mathcal{X}_{s-2}\rangle=0\,,
\\ [6pt]
&&
\mathcal{M}|\mathcal{Z}_{s-1}\rangle+L^+|\mathcal{X}_{s-2}\rangle+
T_0\sigma|\mathcal{V}_{s-1}\rangle=0\,.
\label{E6}
\end{eqnarray}
The corresponding gauge transformations \p{gau-tr-brst} for the component equations look like:
\be\lb{ga-tr-comp-0}
\delta|\Phi_s\rangle=L^+|\Xi_{s-1}\rangle\,,\qquad
\delta|\mathcal{X}_{s-2}\rangle=L|\Xi_{s-1}\rangle\,,\qquad
\delta|\mathcal{V}_{s-1}\rangle=-T_0\sigma|\Xi_{s-1}\rangle\,,
\ee
\be
\delta|\mathcal{Z}_{s-1}\rangle=L_0|\Xi_{s-1}\rangle\,.
\ee

Since the matrix $\mathcal{M}$ is non-singular when acting on the vector $|\mathcal{Z}_{s-1}\rangle$, $s>1/2$,
the equation \eqref{E6} is algebraic with respect to the vector $|\mathcal{Z}_{s-1}\rangle$
and allows it to be expressed in terms of other vectors:
\begin{equation}\lb{E6-invers}
|\mathcal{Z}_{s-1}\rangle=-\mathcal{M}^{-1}
\Bigl(
L^+|\mathcal{X}_{s-2}\rangle+
T_0\sigma|\mathcal{V}_{s-1}\rangle
\Bigr)\,.
\end{equation}
As a result, the model of the massless half-integer spin field under consideration
is described only by vectors $|\Phi_{s}\rangle$,
$|\mathcal{X}_{s-2}\rangle$ and $|\mathcal{V}_{s-1}\rangle$.
These vectors are governed by equations of motion \p{E0} and \p{E4}, as well as equation
\be\lb{E9}
L|\Phi_{s}\rangle
-\mathcal{K}\mathcal{M}^{-1}T_0\sigma|\mathcal{V}_{s-1}\rangle
-\left(1+\mathcal{K}\mathcal{M}^{-1}\right)L^+|\mathcal{X}_{s-2}\rangle
=0\,,
\ee
which is derived from equation \p{E2} by substituting \p{E6-invers}.
This system is also subject to the gauge symmetry described by expressions \p{ga-tr-comp-0}. The gauge transformation for the expression $|\mathcal{Z}_{s-1}\rangle$ \p{E6-invers} is fulfilled automatically due to equations \p{ga-tr-comp-0}.

It should be emphasized that the overall validity of the BRST approach in the theory of free higher-spin fields is ensured by the fact that the equations of motion derived from the fundamental principle \p{Q-eq} identically reproduce the given mass-shell conditions (the conditions \p{eqs-Phi} in the given case).
General procedure of deriving the mass-shell conditions from the BRST equations of motion is based on partial gauge fixing and discussed in many works on BRST approach in higher-spin theory (see, e.g., \cite{BKP}, \cite{BGK}, \cite{Buchbinder:2015kca}, \cite{BFK}, \cite{Buchbinder:2026cmo} and references therein) and we do not focus on this here.

Here we show that the mass shell conditions \p{eq-phi-0} follow from equations \p{E0}, \p{E4} and \p{E9} and gauge transformations \p{ga-tr-comp-0}.

First, vectors $|\Phi_s\rangle$,
$|\mathcal{X}_{s-2}\rangle$,
and $|\mathcal{V}_{s-1}\rangle$, remaining after eliminating vector $|\mathcal{Z}_{s-1}\rangle$ and which will participate in the Lagrangian description, together describe the spin-tensor field with $s$ vector indices and one 4-component Dirac index. In this case, vector $|\mathcal{X}_{s-2}\rangle$ describes the trace part of this spin-tensor, and vector $|\mathcal{V}_{s-1}\rangle$ describes the $\gamma$-trace part. The vector $|\Phi_s\rangle$ describes
the traceless and $\gamma$-traceless part.

The next step is to impose the gauge
\be\lb{dD-gauge}
L|\Phi_{s}\rangle
-L^+|\mathcal{X}_{s-2}\rangle
=0\,,
\ee
which is a generalization of the de Donder gauge (the normal gauge) to half-integer spins. This gauge, which is natural in higher-spin field theory, relates the divergence of physical fields to the derivative of the trace part.
The residual gauge symmetry is described by transformations \p{ga-tr-comp-0},
in which the gauge parameter obeys condition $L_0 |\Xi_{s-1}\rangle=0$.
This residual gauge symmetry allows for the complete gauging of
the trace vector $|\mathcal{X}_{s-2}\rangle=0$ and
the $\gamma$-trace vector $|\mathcal{V}_{s-1}\rangle=0$.
As a result, due to the equations \p{E0} and \p{dD-gauge}
the remaining states $|\Phi_{s}\rangle$ obey
$T_0|\Phi_{s}\rangle=0$, $L|\Phi_{s}\rangle=0$, which coincides with equations \p{eq-phi-0}.
That is, we are left with states
$|\varphi^{(+)}_{p+1,p}\rangle$ and
$|\varphi^{(-)}_{p,p+1}\rangle$, which describe massless helicity fields $\pm s$, respectively. In the next subsection, we will show that the Lagrangians for massless fields $|\varphi^{(+)}_{p+1,p}\rangle$ and
$|\varphi^{(-)}_{p,p+1}\rangle$ are decoupled.

\subsection{Lagrangian for masslesss half-integer higher-helicity fields}
Let us proceed now to the Lagrangian construction.
Since\ $\mathcal{M}|\mathcal{V}_{s-1}\rangle=p^2|\mathcal{V}_{s-1}\rangle$, \
$\mathcal{M}L^+|\mathcal{X}_{s-2}\rangle=p^2 L^+|\mathcal{X}_{s-2}\rangle$, \
$p=s-\frac12$, \
one gets
$$
\mathcal{K}\mathcal{M}^{-1}|\mathcal{V}_{s-1}\rangle=
\frac{2p+1}{p^2}\,|\mathcal{V}_{s-1}\rangle\,,\qquad
\mathcal{K}\mathcal{M}^{-1} L^+|\mathcal{X}_{s-2}\rangle=
\frac{2p+1}{p^2}\,L^+|\mathcal{X}_{s-2}\rangle
$$
and equation \p{E9} is rewritten as:
\be\lb{E9a}
L|\Phi_{s}\rangle
-\frac{2p+1}{p^2}\,T_0\sigma|\mathcal{V}_{s-1}\rangle
-\frac{(p+1)^2}{p^2}\,L^+|\mathcal{X}_{s-2}\rangle
=0\,.
\ee

One can show that the equations \p{E0}, \p{E4} and \p{E9a} are the equations of motion for the following
Lagrangian:
\begin{eqnarray}
\label{LagrFock}
\mathcal{L}
&=&
\sigma\langle\bar\Phi_{s}|
T_0|\Phi_{s}\rangle
\ -\ \sigma\,\frac{(p+1)^2}{p^2}\,\langle\bar{\mathcal{X}}_{s-2}|
T_0|\mathcal{X}_{s-2}\rangle
\ -\ \sigma\,\frac{2p+1}{p^2}\,\langle\bar{\mathcal{V}}_{s-1}|T_0|\mathcal{V}_{s-1}\rangle
\\ [7pt]
&&{}
+\langle\bar{\mathcal{V}}_{s-1}|\,\Bigl\{L|\Phi_{s}\rangle
-\frac{(p+1)^2}{p^2}\,L^+|\mathcal{X}_{s-2}\rangle
\Bigr\}
\ +\
\Bigl\{\langle\bar\Phi_{s}|L^+
-\frac{(p+1)^2}{p^2}\,\langle\bar{\mathcal{X}}_{s-2}|
L\Bigr\}\,|\mathcal{V}_{s-1}\rangle \,.
\nonumber
\end{eqnarray}
This Lagrangian is invariant with respect to gauge transformations \p{ga-tr-comp-0}.

In the case under consideration, upon substituting the two-component vectors
\p{Phi}, \p{bPhi-ex}, \p{2-vect} and \p{b2-vect}, the Lagrangian \p{LagrFock} takes the form of a sum of two Lagrangians:
\be\lb{L-0-pm}
\mathcal{L}=\mathcal{L}_{+} +\mathcal{L}_{-}\,.
\ee
Each of these Lagrangians involves only half of the components of the two-component vectors.
Specifically, first Lagrangian in \p{L-0-pm} uses only first components in $|\Phi_{s}\rangle$,
$|\mathcal{X}_{s-2}\rangle$ and second component in $|\mathcal{V}_{s-1}\rangle$.
It has, up to a constant, the following form:
\begin{eqnarray}
\mathcal{L}_{+}&=&
\langle\bar{\varphi}^{(+)}_{p,p+1}| t\,|\varphi^{(+)}_{p+1,p}\rangle
\ -\ \frac{(p+1)^2}{p^2}\,\langle\bar{\chi}^{(+)}_{p-2,p-1}|
t\,|\chi^{(+)}_{p-1,p-2}\rangle
\ -\ \frac{2p+1}{p^2}\,\langle\bar{v}^{(+)}_{p,p-1}| \tilde t\,|v^{(+)}_{p-1,p}\rangle
\nonumber
\\ [7pt]
&&{}
+\langle\bar{v}^{(+)}_{p,p-1}|\,\Bigl\{l\,|\varphi^{(+)}_{p+1,p}\rangle
-\frac{(p+1)^2}{p^2}\,l^+\,|\chi^{(+)}_{p-1,p-2}\rangle
\Bigr\}
\nonumber
\\ [7pt]
&&{}
+ \Bigl\{\langle\bar{\varphi}^{(+)}_{p,p+1}|\,l^+ -
\frac{(p+1)^2}{p^2}\,\langle\bar{\chi}^{(+)}_{p-2,p-1}|\,l
\Bigr\}\,|v^{(+)}_{p-1,p}\rangle
\,.
\end{eqnarray}
This Lagrangian is invariant with respect gauge transformations \p{ga-tr-comp-0}, which have the form:
\be
\delta|\varphi^{(+)}_{p+1,p}\rangle=l^+\,|\xi^{(+)}_{p,p-1}\rangle\,,
\qquad
\delta|v^{(+)}_{p-1,p}\rangle={}-t\, |\xi^{(+)}_{p,p-1}\rangle\,,
\qquad
\delta|\chi^{(+)}_{p-1,p-2}\rangle=l\, |\xi^{(+)}_{p,p-1}\rangle\,.
\ee
The second Lagrangian in \p{L-0-pm} uses only second components in $|\Phi_{s}\rangle$,
$|\mathcal{X}_{s-2}\rangle$ and first component in $|\mathcal{V}_{s-1}\rangle$
and has, up to a constant, the form:
\begin{eqnarray}
\mathcal{L}_{-}&=&
\langle\bar{\varphi}^{(-)}_{p+1,p}|\tilde t\,|\varphi^{(-)}_{p,p+1}\rangle
-\frac{(p+1)^2}{p^2}\,\langle\bar{\chi}^{(-)}_{p-1,p-2}|\tilde t\,|\chi^{(-)}_{p-2,p-1}\rangle
-\frac{2p+1}{p^2}\,\langle\bar{v}^{(-)}_{p-1,p}|t|v^{(-)}_{p,p-1}\rangle
\nonumber
\\ [7pt]
&&{}
+\langle\bar{v}^{(-)}_{p-1,p}|\,\Bigl\{
l\,|\varphi^{(-)}_{p,p+1}\rangle
-\frac{(p+1)^2}{p^2}\,l^+|\chi^{(-)}_{p-2,p-1}\rangle
\Bigr\}
\nonumber
\\ [7pt]
&&{}
+ \Bigl\{\langle\bar{\varphi}^{(-)}_{p+1,p}| \,l^+
-\frac{(p+1)^2}{p^2}\,\langle\bar{\chi}^{(-)}_{p-1,p-2}|\,l \Bigr\}\,|v^{(-)}_{p,p-1}\rangle
\,.
\end{eqnarray}
This Lagrangian is invariant with respect the following gauge transformations:
\be
\delta|\varphi^{(-)}_{p,p+1}\rangle=l^+\,|\xi^{(-)}_{p-1,p}\rangle\,,
\qquad
\delta|v^{(-)}_{p,p-1}\rangle={}-\tilde t\,|\xi^{(-)}_{p-1,p}\rangle\,,
\qquad
\delta|\chi^{(-)}_{p-2,p-1}\rangle=l\, |\xi^{(-)}_{p-1.p}\rangle\,.
\ee

Since the Lagrangian \p{LagrFock} leads to equations of motion \p{E0}, \p{E4}, \p{E9a} and these in turn reproduce the given mass-shell conditions \p{eqs-Phi} we can conclude that these mass-shell conditions correspond to the Lagrangian \p{LagrFock}.
The Lagrangian can be easily expressed in terms of standard spin-tensor fields after calculating the vacuum expectation values for product of annihilation and creation operators. Besides, it is worth pointing out that at all stages of the description, we from the very beginning utilize the fields satisfying trace-free conditions. It should be emphasized that the mass-shell conditions \p{eqs-Phi} being written in terms of component spin-tensor fields are the same as those used in the work of Fang and Fronsdal \cite{FaFro}. Since the equations of motion reproduce the conditions defining on-shell conditions, it is clear that the Lagrangian \p{LagrFock} can be reduced to Fang-Fronsdal one.

Let us explicitly specify the component decomposition of the Fock space vectors in terms of standard spin-tensor fields.
Vectors $|\varphi^{(+)}_{p+1,p}\rangle$ and $|v^{(+)}_{p-1,p}\rangle$ contain fields
$\varphi^{(+)}_{\alpha(p+1)\dot\alpha(p)}$ and $v^{(+)}_{\alpha(p-1)\dot\alpha(p)}$.
These fields are the $\sigma$-traceless and $\sigma$-trace parts of the spin-tensor field
$\varphi^{(+)}_{\beta\alpha(p)\dot\alpha(p)}=
\varphi^{(+)}_{(\beta\alpha(p))\dot\alpha(p)}+\epsilon_{\alpha\beta}v^{(+)}_{\alpha(p-1)\dot\alpha(p)}$.
Similarly, vectors $|\varphi^{(-)}_{p,p+1}\rangle$ and $|v^{(-)}_{p,p-1}\rangle$ contain the fields
which combine in the spin-tensor field
$\varphi^{(-)}_{\dot\beta\alpha(p)\dot\alpha(p)}$.
Collectively, the fields $\varphi^{(+)}_{\beta\alpha(p)\dot\alpha(p)}$ and
$\varphi^{(-)}_{\dot\beta\alpha(p)\dot\alpha(p)}$ constitute the field with symmetrized $p$ vector indices and one Dirac index.
The physical field is the $\gamma$-traceless one  formed by the fields
$\varphi^{(+)}_{\alpha(p+1)\dot\alpha(p)}$ and $\varphi^{(-)}_{\alpha(p)\dot\alpha(p+1)}$.
However, the Lagrangian also employs the $\gamma$-traceless field
with symmetrized $p-1$ vector indices and one Dirac index formed by
$v^{(+)}_{\alpha(p-1)\dot\alpha(p)}$ and $v^{(-)}_{\alpha(p)\dot\alpha(p-1)}$.

\setcounter{equation}0

\section{Massive half-integer higher-spin field Lagrangian
formulation in $4d$}

Let us proceed to the construction of a Lagrangian formulation for a field of arbitrary half-integer spin. Our next purpose  is massive fields, where we intend to apply the experience gained in the previous sections concerning massless fields.

In the massive case $\sf{m}\neq 0$, the conditions defining the mass shell are the conditions \p{L-eq} and \p{Tm-eq}.
Therefore, the set of operators defining the mass shell consists of the operators
\be
\label{op-m}
T_{\sf{m}}\,,\quad L_{\sf{m}}\,,\quad L\,,\quad L^+\,.
\ee
Although the set of operators \p{op-m} in the massive case is analogous to the set \p{op0} for the massless case,
there is an essential difference between them.

The algebra for the operators \p{op-m} is given by the (anti)commutators  \p{L-alg}, \p{Tm-alg} and \p{TL-com}.
In the massless case, this algebra is closed. However, in the massive case, it becomes non-closed.
Specifically, the commutator $[L^+,L]$ contains the term $\mathcal{K}\sf{m}^2$.
That is, if the operators \p{op-m} are viewed as constraints, as is done in the BFV-BRST formulation,
then constraints $L$ and $L^+$ are second-class ones.

It is well known that the BFV approach is applicable only to theories containing first-class constraints. To apply this approach to the theory under consideration -- which involves massive fields -- it is convenient to employ a conversion procedure
\cite{FSh,BatF,EM} that transforms a system with second-class constraints into one with first-class constraints. It is achieved by extension of the Fock space by additional variables with specific modifications of the constraints. As a result we obtain a first-class system in terms of modified constraints. We will extending the Fock space by new ghost variables and perform the conversion of constraints within this extended spaces in the form discussed in Refs. \cite{Buchbinder:2026cmo}, \cite{BFK}.

\subsection{Extensions of the Fock space}
In this subsection we will discuss a conversion of the Fock space vectors.

We begin with the Fock space introduced in the previous section when considering the massless case.
It is determined in terms of ghost oscillators
$\bar{c}_{\dot{\alpha}}$, $c^\alpha$, $\bar{a}^{\dot{\alpha}}$,
$a_\alpha$ and  ghost coordinates and momenta
$q_{0}$, $\eta_{0}$, $\eta$, ${\eta}^{+}$, $p_0$, $\mathcal{P}_{0}$, $\mathcal{P}^{+}$,
$\mathcal{P}$ acting on the vacuum $|0\rangle$, as pointed out in \p{ac-vac} and \p{ghost-vac}.\footnote{In comparison with the massless case, we added the ghost oscillators.}

The Fock space in the massive case is additional extension of the Fock space of massless theory by introducing additional ghost operators.
The number of these operators must be equal to the number of second-class constraints
to be converted into first-class constraints.
Since we have two second-class constraints, $L$ and $L^+$, it suffices to introduce two additional operators, which are chosen to be (even) bosonic oscillators $b$ and $b^+=(b)^{+}$ subject to the standard commutation relations:
\be
[b,b^+]=1\,.
\label{b-com}
\ee
The new extended vacuum $|0\rangle$ is defined, besides the conditions \p{ac-vac} and \p{ghost-vac}, by
the conditions
\be
b\,|0\rangle  \ = \ 0\,,\qquad \langle 0|\,b^+  \ =
\ 0\,. \label{b-vac}
\ee
The ghost numbers for the operators $b$ and $b^+$ are zero.
Furthermore, under ${}^\dagger$-conjugation, the operators $b$ and $b^+$ are mutually conjugate
: $b^\dagger=b^+$.

As before, fixed-spin vectors are eigenvectors of the spin operator.
However, in the case of the Fock space extended by operators  $b$ and $b^+$,
the the spin operator \p{cS1-def} should also be extended by these new oscillators. Such generalization
is realized as follows:
\be\lb{cS1m-def}
\hat{\mathbf{S}}=\mathbf{S} +\mathrm{n}=\hat{\mathcal{S}}+\eta^+ \mathcal{P} + \mathcal{P}^+\eta\,,
\ee
where the operator $\mathrm{n}$ has the form
\be \label{n-op}
\mathrm{n}:=b^+ b\,.
\ee
The operator
\be\lb{cS2m-def}
\hat{\mathcal{S}}=\mathcal{S}+\mathrm{n}
\ee
is the generalized spin operator in the Fock space without ghost coordinates and momenta.
The operator \p{cS1m-def} is Hermitian with respect to ${}^\dagger$-conjugation \p{conj-m}:
$\hat{\mathbf{S}}^\dagger=\hat{\mathbf{S}}$.

The BRST vector $|\hat\Psi_s\rangle$ and its conjugate $\langle\hat{\bar\Psi}_s|$, describing massive spin $s$ state, satisfy equations
\be\lb{cSm-Phi}
\hat{\mathbf{S}}\, |\hat\Psi_s\rangle = s\, |\hat\Psi_s\rangle\,,\qquad
\langle\hat{\bar\Psi}_s|\,\hat{\mathbf{S}} = s\, \langle\hat{\bar\Psi}_s|\,,
\ee
which are massive generalizations of the massless equations \p{cS-Phi}.
Thus, the vectors of the extended BRST space under
consideration with zero ghost number have the following most
general form:
\begin{eqnarray} \label{Psi-s-m}
|\hat\Psi_s\rangle &=& |\hat\Phi_s\rangle \,+\, \eta_0\mathcal{P}^+|\hat{\mathcal{Z}}_{s-1}\rangle
\,+\,\eta^+\mathcal{P}^+|\hat{\mathcal{X}}_{s-2}\rangle
\,+\,q_0\mathcal{P}^+|\hat{\mathcal{V}}_{s-1}\rangle \,,
\\ [6pt]
\label{bPsi-s-m}
\langle\hat{\bar\Psi}_s| &=&
\langle\hat{\bar\Phi}_s| \,+\,
\langle\hat{\bar{\mathcal{Z}}}_{s-1}|\mathcal{P}\eta_0 \,+\,
\langle\hat{\bar{\mathcal{X}}}_{s-2}|\mathcal{P}\eta\,+\,
\langle\hat{\bar{\mathcal{V}}}_{s-1}|\mathcal{P}q_0 \,,
\end{eqnarray}
which are massive counterparts of massless expansions \p{Psi-s} and \p{bPsi-s}.
The component vectors in \p{Psi-s-m} and \p{bPsi-s-m} satisfy the conditions
$$
\hat{\mathcal{S}}|\hat\Phi_s\rangle = s |\hat\Phi_s\rangle\,,\quad
\hat{\mathcal{S}}|\hat{\mathcal{Z}}_{s-1}\rangle=(s-1)|\hat{\mathcal{Z}}_{s-1}\rangle\,,\quad
\hat{\mathcal{S}}|\hat{\mathcal{X}}_{s-2}\rangle=(s-2)|\hat{\mathcal{X}}_{s-2}\rangle\,,\quad
\hat{\mathcal{S}}|\hat{\mathcal{V}}_{s-1}\rangle=(s-1)|\hat{\mathcal{V}}_{s-1}\rangle\,,
$$
$$
\langle\hat{\bar\Phi}_s|\hat{\mathcal{S}} = s \langle\hat{\bar\Phi}_s|\,,\quad
\langle\hat{\bar{\mathcal{Z}}}_{s-1}|\hat{\mathcal{S}}=(s-1)\langle\hat{\bar{\mathcal{Z}}}_{s-1}|\,,\quad
\langle\hat{\bar{\mathcal{X}}}_{s-2}|\hat{\mathcal{S}}=(s-2)\langle\hat{\bar{\mathcal{X}}}_{s-2}|\,,\quad
\langle\hat{\bar{\mathcal{V}}}_{s-1}|\hat{\mathcal{S}}=(s-1)\langle\hat{\bar{\mathcal{V}}}_{s-1}|
$$
and have the following decompositions($p=s-1/2$):
\be\lb{decomp-m}
\begin{array}{lll}
&\displaystyle
|\hat{\Phi}_{s}\rangle= \sum\limits_{k=0}^{p} (b^+)^{p-k} |\Phi_{k+1/2}\rangle\,,\qquad&\displaystyle
|\hat{\mathcal{Z}}_{s-1}\rangle=\sum_{k=0}^{p-1} (b^+)^{p-1-k} |\mathcal{Z}_{k+1/2}\rangle\,,  \\ [9pt]
&\displaystyle
\qquad\quad |\hat{\mathcal{X}}_{s-2}\rangle= \sum_{k=0}^{p-2} (b^+)^{p-2-k} |{\mathcal{X}}_{k+1/2}\rangle\,,\qquad&
\displaystyle\qquad\quad
|\hat{\mathcal{V}}_{s-1}\rangle=\sum_{k=0}^{p-1} (b^+)^{p-1-k} |\mathcal{V}_{k+1/2}\rangle\,,  \\ [9pt]
&\displaystyle
\langle\hat{\bar\Phi}_s|= \sum_{k=0}^{p} \langle{\bar\Phi}_{k+1/2}|(b)^{p-k} \,,\qquad&\displaystyle
\langle\hat{\bar{\mathcal{Z}}}_{p-1}|=\sum_{k=0}^{p-1}
\langle{\bar{\mathcal{Z}}}_{k+1/2}|(b)^{p-1-k} \,,  \\ [9pt]
&\displaystyle
\qquad\quad\langle\hat{\bar{\mathcal{X}}}_{s-2}|= \sum_{k=0}^{p-2}
\langle\bar{{\mathcal{X}}}_{k+1/2}|(b)^{p-2-k} \,,\qquad&\displaystyle\qquad\quad
\langle\hat{\bar{\mathcal{V}}}_{s-1}|=\sum_{k=0}^{p-1}
\langle{\bar{\mathcal{V}}}_{k+1/2}|(b)^{p-1-k}\,,
\end{array}
\ee
where the vectors $|\Phi_{k+1/2}\rangle$, $|\mathcal{Z}_{k+1/2}\rangle$, $|\mathcal{X}_{k+1/2}\rangle$, $|\mathcal{V}_{k+1/2}\rangle$
and $\langle\bar{\Phi}_{k+1/2}|$, $\langle\bar{\mathcal{Z}}_{k+1/2}|$,
$\langle\bar{\mathcal{X}}_{k+1/2}|$, $\langle\bar{\mathcal{V}}_{k+1/2}|$
in these decompositions are two-component ones and have the forms specified in
\p{Phi}, \p{2-vect} and \p{bPhi-ex}, \p{b2-vect}.

We point out that in the conversion scheme, the vectors $|\hat\Psi_s\rangle$ and $\langle\hat{\bar\Psi}_s|$ satisfy the conditions
\be\lb{U-hat-Psi-0}
\mathcal{U}\,|\hat\Psi_s\rangle=0\,,\qquad \langle\hat{\bar\Psi}_s|\,\mathcal{U}=0\,
\ee
analogous to the conditions \p{U-Phi-0} and \p{U-Psi-0} in massless theory.

\subsection{Conversion of the constraints}
In the previous subsection we discussed a conversion of vectors. Now let us consider a conversion of constraint operators.
In this context, the conversion means to adding to the given constraint operators of massive theory some additional parts depending on auxiliary ghost oscillators so as to obtain a first-class constraint system.

We begin with conversion of even operators $L_m,\, L,\, L^+$ and denote the corresponding converted (or hat) operators as follows:
\be\lb{conv-L}
\hat L_{\sf{m}}=L_{\sf{m}}+L^\prime_{\sf{m}}\,,\qquad
\hat L=L+L^\prime\,,\qquad
\hat L^+ =L^+ + L^{\prime\, +}\,,
\ee
where additional parts are marked by prime. To construct these additional parts we will take into account that the constraint operators $L_m,\, L,\, L^+$ both in the integer-spin case and in the half-integer spin case satisfy the same algebra that allows us to use  the results of \cite{BFK} obtained for the integer-spin case.
This leads to the following additional parts:
\be\lb{L-prime}
L^\prime_{\sf{m}}=0\,,\qquad
L^{\prime}={\sf{m}}\left(2s-\mathrm{n}\right)^{1/2}b\,,\qquad
L^{\prime\, +}={\sf{m}}b^+\left(2s-\mathrm{n}\right)^{1/2}\,.
\ee
As a result, the algebra of converted operators is written in the form:
\be\lb{L-alg-hat}
[\hat L^+,\hat L]= \mathcal{K}\,\hat L_{\sf m}+
2{\sf m}^2\left(\hat{\mathcal{S}}+1-s \right)\,,\qquad
[\hat L_{\sf m},\hat L]=
[\hat L_{\sf m},\hat L^+]=0\,,
\ee
which is a modification of the algebra \p{L-alg}. The algebra \p{L-alg-hat} is obviously unclosed. This algebra is used to prove nilpotency of the BRST charge. Looking a little bit ahead, let us note that when checking the nilpotency, the commutator $[\hat L^+,\hat L]$ will appear with a factor $\eta^+\eta$. Then, after some transformations, we will see that the second term in the commutator $[\hat L^+,\hat L]$ is effectively equal to
$2{\sf m}^2 \big(\hat{\mathbf{S}}-s \big)$ where $\hat{\mathbf{S}}$ is defined in \p{cS1m-def}
(in process of such transformations the 1 is cancelled). This term vanishes on the BRST vector $|\hat\Psi_s\rangle$ due to condition \p{cSm-Phi}.
Therefore, on the space of the vectors $|\hat\Psi_s\rangle$,
in the BRST charge the operators $\hat L_{\sf{m}}$, $\hat L$ and $\hat L^+$ form
a closed algebra (that is, they form the first-class constraints in fact).

Converted operators satisfy commutators (see similar ones \p{L-S-alg})
\be\lb{L-S-alg-hat}
[\hat{\mathcal{S}},\hat L_{\sf m}]=0\,,\qquad
[\hat{\mathcal{S}},\hat L]={} -\hat L\,,\qquad
[\hat{\mathcal{S}},\hat L^+]=\hat L^+\,.
\ee
where the operator $\hat{\mathcal{S}}$ is defined in \p{cS2m-def}.
It remains to find the modified operator $\hat T_{\sf m}$
corresponding to the odd operator
$T_{\sf m}$  defined in \p{Tm-def}.

The modified operator $\hat T_{\sf m}$ must satisfy the relations
similar to the commutators in \p{TL-com}. A natural generalization of these is given by algebraic relations
\be\lb{TL-com-c}
[\hat T_{\sf m},\hat L_{\sf m}]=0\,,
\qquad
[\hat T_{\sf m},\hat L]={}-i{\sf m}\sigma\hat\gamma \hat L\,,
\qquad
[\hat T_{\sf m},\hat L^+]={}i{\sf m}\sigma\hat\gamma \hat L^+\,.
\ee
The operator, which satisfies these relations, has the form
\be\lb{T-m-hat}
\hat T_{\sf m}=T_{\sf m}+i{\sf m}\sigma \big(\mathrm{n}+c \big)\hat\gamma\,,
\ee
where $c$ is an arbitrary numerical parameter that is yet undetermined.
As we shall see below, the constant $c$ will take the form $c=\alpha s+\beta$,
and we need to determine only the constants $\alpha$ and $\beta$.

The square of the operator $\hat T_{\sf m}$ (half of its anticommutator), defined in \p{T-m-hat},
is equal to\footnote{It is used here that
$
\left(
\begin{array}{cc}
2\bar N+1 & 0 \\
0 & 2N+1 \\
\end{array}
\right)=2\mathcal{S}-\hat\gamma\, \mathcal{U}$.
For all vectors appearing in our consideration, which are of the form
$\left(\!\!
\begin{array}{c}
|\psi_{p+1,p}\rangle \\  [3pt]
|\chi_{p,p+1}\rangle \\
\end{array}
\!\!\right)
$
as in \p{Phi}, the equality
$\mathcal{U}\left(\!\!
\begin{array}{c}
|\psi_{p+1,p}\rangle \\  [3pt]
|\chi_{p,p+1}\rangle \\
\end{array}
\!\!\right)=0
$
holds.}
\begin{eqnarray}
\nonumber
\hat T_{\sf m}^2&=&
\hat L^+\hat L\
-\ \big(L^{\prime\, +}\hat L + L^{\prime} \hat L^+ \big)
\ +\ \mathcal{M} L_{\sf m} \ +\ {\sf m}\, \mathcal{R}  \ +\
{\sf m}^2(\mathrm{n}+c)\hat\gamma\, \mathcal{U}\\ [7pt]
&&
{}-{\sf m}^2\Big\{\big(\mathrm{n}+a \big)\big(2\mathcal{S}+\mathrm{n}+c+1\big)  +
\big(\mathrm{n}-2s \big)\big(\mathrm{n}+1\big) \Big\}\,.
\lb{Tm-alg-c}
\end{eqnarray}

Thus, we have found converted operators (constraints)
\p{conv-L} and \p{T-m-hat}, that is,
$\hat L_{\sf{m}}$, $\hat L$, $\hat L^+$ and $\hat T_{\sf m}$,
the algebra of which is presented in
\p{L-alg-hat}, \p{TL-com-c} and \p{Tm-alg-c}.
Note that this superalgebra satisfies all graded Jacobi identities for any value of $a$. The operator $\hat T_{\sf m}^2$ \p{Tm-alg-c} will be used bellow to prove the nilpotency of BRST charge.

\subsection{The BRST charge}

Let us move on to the finding of the BRST charge. First of all one note that the parameter $c$ in \p{Tm-alg-c}
can be fixed by the requirement that the BRST operator built in terms of the new constraints $\hat{L}_{\sf{m}}$, $\hat{L}$, $\hat{L}^{+}$
and $\hat{T}_{\sf{m}}$ is Hermitian and nilpotent on the space of the vectors \p{Psi-s} and \p{bPsi-s}.
That is, we will construct a BRST charge $Q$ such that the following conditions hold:
\be\label{Q-0}
\langle\hat{\bar{\Psi}}_{s}|Q^\dagger|\Psi_{s}\rangle=
\langle\hat{\bar{\Psi}}_{s}|Q|\bar\Psi_{s}\rangle\,,\qquad
\langle\hat{\bar{\Psi}}_{s}|Q^2|\bar\Psi_{s}\rangle=0\,.
\ee
The first is the condition of hermiticity and the second one is the condition of nilpotency in the extended
Fock space of the vectors $|\hat\Psi_{s}\rangle$ and $\langle\hat{\bar{\Psi}}_{s}|$
defined in \p{Psi-s-m} and \p{bPsi-s-m}.
Taking into account the conditions \p{cSm-Phi} and \p{U-hat-Psi-0} for vectors  $|\hat\Psi_{s}\rangle$ and $\langle\hat{\bar{\Psi}}_{s}|$,
the second of relations \p{Q-0} will evidently be
fulfilled if the operator  $Q^2$ has the form
\be\label{Q-2}
Q^2=\mathcal{B}\left(\hat{\mathbf{S}}-s \right)+\left(\hat{\mathbf{S}}-s \right)\mathcal{B}^\dagger +
\mathcal{C}\,\mathcal{U}-\mathcal{U} \,\mathcal{C}^\dagger\,,
\ee
where $\mathcal{B}$ and $\mathcal{C}$ are some arbitrary operators. Below we will construct the BRST charge satisfying the
relations \p{Q-2}.

We consider the BRST charge associated with the operators \p{conv-L}, \p{T-m-hat}, satisfying the algebra \p{L-alg-hat}, \p{TL-com-c}, \p{Tm-alg-c},
in the following form:
\begin{eqnarray}
Q
&=&
q_0\hat T_{\sf{m}}+\eta_0\hat L_{\sf{m}}+\eta^+\hat L +\eta \hat L^+
\nonumber
\\[4pt]
&&
{}+\,\left( \mathcal{K}\eta^+\eta - \mathcal{M} q_0^2\right)\mathcal{P}_0
\,-\, \frac12\,q_0^2\left( \hat L\mathcal{P}^+  + \hat L^+\mathcal{P} \right)
\nonumber
\\[4pt]
&&
{}+\, q_0^2\left( L^{\prime}\mathcal{P}^+  + L^{\prime\, +}\mathcal{P} \right)\,+\,
i {\sf{m}} q_0 \sigma\hat\gamma\left(\eta^+ \mathcal{P} + \mathcal{P}^+ \eta \right)
\nonumber
\\[4pt]
&&{}
-\, \frac12\, \mathcal{K} q_0^2\left(\eta^+ \mathcal{P} + \mathcal{P}^+ \eta \right)\mathcal{P}_0
\,+\,\frac14\, \mathcal{K}q_0^4\mathcal{P}^+\mathcal{P}\mathcal{P}_0 \,
\label{BRST-m}
\end{eqnarray}
and show that it is nolpotent. First line in \p{BRST-m} is written the  standard way in terms of constraints marked with "hats". Subsequent terms are obtained by replacing the operators $L_0$, $L$, $L^+$, and $T_0$ in the BRST charge \p{BRST} for the massless theory with the operators $\hat L_{\sf{m}}$, $\hat L$, $\hat L^+$, and $\hat T_{\sf{m}}$, while also accounting for the additional terms that arise in the relations \p{TL-com-c} and \p{Tm-alg-c} compared to the massless theory.

Using (anti)commutators  \p{L-alg-hat}, \p{TL-com-c}, \p{Tm-alg-c},
we find that the square of the BRST charge \p{BRST-m} is equal to
\begin{eqnarray}
Q^2&=&
{}2{\sf{m}}^2\eta\eta^+\big(\hat{\mathbf{S}}-s \big) \ +\
\frac12\,{\sf{m}}^2q_0^4\mathcal{P}\mathcal{P}^+\big(\hat{\mathbf{S}}-s \big) \ +\
{\sf{m}}q_0^2\mathcal{R}\ +\
{\sf{m}}^2q_0^2\left(\eta^+ \mathcal{P} + \mathcal{P}^+ \eta \right)
\hat\gamma\,\mathcal{U}
\nonumber
\\[0.5em]
&&{}
-\, {\sf{m}}^2q_0^2\,\big(2\mathrm{n}+\eta^+ \mathcal{P} + \mathcal{P}^+ \eta+2a \big)\big(\hat{\mathbf{S}}-s \big) \ +\
c(c+2s+1)
\, .
\label{Q2-m}
\end{eqnarray}
We see that all terms in \p{Q2-m} besides the last term are equal to zero on the vectors $|\hat\Psi_s\rangle$ defined in \p{Psi-s-m}.
The condition that the the last term in \p{Q2-m} vanishes  fixes the value of the constant $c$. Specifically, for the BRST charge to be nilpotent,
$c$ must take one of two values:
\be\lb{a-val}
\mathbf{a)}\ \ \ c=0\qquad\qquad\mbox{or}\qquad\qquad \mathbf{b)}\ \ \ c={}-2s-1\,.
\ee
For these values of $c$, the converted odd constraint \p{T-m-hat} takes the form:
\be\lb{T-m-hat-expl}
\mathbf{a)}\ \ \ \hat T_{\sf m}=T_{\sf m}+i{\sf m}\sigma \mathrm{n}\hat\gamma\qquad\mbox{or}\qquad
\mathbf{b)}\ \ \ \hat T_{\sf m}=T_{\sf m}+i{\sf m}\sigma \big(\mathrm{n}-2s-1 \big)\hat\gamma
\ee
Its square \p{Tm-alg-c} in these cases is equal to
\begin{eqnarray}
\nonumber
\mathbf{a)}\ \ \ \hat T_{\sf m}^2&=&
\hat L^+\hat L\
-\ \big(L^{\prime\, +}\hat L + \hat L^+ L^{\prime} \big)
\ +\ \mathcal{M} L_{\sf m} \\ [7pt]
&&
{}-2{\sf m}^2\, \mathrm{n} \big(\hat{\mathcal{S}}-s\big)
\ +\ {\sf m}\, \mathcal{R}  \ +\
{\sf m}^2 \mathrm{n} \hat\gamma\, \mathcal{U}  \,.
\lb{Tm-alg-c-expl-1}
\end{eqnarray}
or
\begin{eqnarray}
\nonumber
\mathbf{b)}\ \ \ \hat T_{\sf m}^2&=&
\hat L^+\hat L\
-\ \big(L^{\prime\, +}\hat L + \hat L^+ L^{\prime} \big)
\ +\ \mathcal{M} L_{\sf m} \\ [7pt]
&&
{}-2{\sf m}^2\,\big(\mathrm{n}-2s-1 \big)\big(\hat{\mathcal{S}}-s\big)
\ +\ {\sf m}\, \mathcal{R}  \ +\
{\sf m}^2(\mathrm{n}-2s-1)\hat\gamma\, \mathcal{U}  \,.
\lb{Tm-alg-c-expl-2}
\end{eqnarray}

Thus, the BRST charge \p{BRST-m} that has been found satisfies all the necessary requirements for constructing the Lagrangian field theory.

\subsection{Equations of motion and the Lagrangian}

The BFV-BRST equation of motion in massive case has the form (see \p{Q-eq}):
\be\lb{Q-eq-m}
Q|\hat\Psi_s\rangle=0\,,
\ee
where the BRST charge $Q$ is defined in \p{BRST-m} and the state vector $|\hat\Psi_s\rangle$
has expansion \p{Psi-s-m}.
Due to nilpotency \p{Q-0} of the BRST charge $Q$ on $|\hat\Psi_s\rangle$,
this state is invariant under BRST transformations (see \p{gau-tr-brst}):
\be\lb{gau-tr-brst-m}
\delta|\hat\Psi_s\rangle=Q|\hat\Lambda_s\rangle\,.
\ee
Here, the gauge vector $|\hat\Lambda_s\rangle$ with the ghost number $-1$ takes the form:
\be
|\hat\Lambda_s\rangle=\mathcal{P}^+|\hat\Xi_{s-1}\rangle\,,
\ee
where the two-vector $|\hat\Xi_{s-1}\rangle$ has the form
\be\lb{decomp-X-m}
|\hat\Xi_{s-1}\rangle=\sum_{k=0}^{p-1} (b^+)^{p-1-k} |\Xi_{k}\rangle\,,
\ee
as in \p{decomp-m} for $|\hat{\mathcal{Z}}_{s-1}\rangle$.

The component form of the BRST equation of motion \p{Q-eq-m} is a system of the following equations:
\begin{eqnarray}
\label{E0-m}
&&
\hat T_{\sf m}|\hat\Phi_{s}\rangle +\hat L^+\sigma|\hat{\mathcal{V}}_{s-1}\rangle =0\,,
\\ [6pt]
\label{E4-m}
&&
\Big(\hat T_{\sf m}+2i{\sf m}\sigma\hat\gamma\Big)|\hat{\mathcal{X}}_{s-2}\rangle+\hat L\sigma|\hat{\mathcal{V}}_{s-1}\rangle
=0\,,
\\ [6pt]
\label{E2-m}
&&
\hat L|\hat\Phi_{s}\rangle+\mathcal{K}|\hat{\mathcal{Z}}_{s-1}\rangle-\hat L^+|\hat{\mathcal{X}}_{s-2}\rangle=0\,,
\\ [6pt]
\label{E6-m}
&&
\mathcal{M}|\hat{\mathcal{Z}}_{s-1}\rangle+ L^+|\hat{\mathcal{X}}_{s-2}\rangle+
\Big(\hat T_{\sf m}+i{\sf m}\sigma\hat\gamma\Big)\sigma|\hat{\mathcal{V}}_{s-1}\rangle
- L^{\prime}|\hat\Phi_{s}\rangle =0\,,
\\ [6pt]
\label{E7-m}
&&
\Big(\hat T_{\sf m}+i{\sf m}\sigma\hat\gamma\Big)|\hat{\mathcal{Z}}_{s-1}\rangle +
L_{\sf m}\sigma|\hat{\mathcal{V}}_{s-1}\rangle=0\,,
\\ [6pt]
\label{E8-m}
&&
L_{\sf m}|\hat\Phi_{s}\rangle - \hat L^+|\hat{\mathcal{Z}}_{s-1}\rangle =0\,,
\\ [6pt]
\label{E9-m}
&&
L_{\sf m}|\hat{\mathcal{X}}_{s-2}\rangle- \hat L|\hat{\mathcal{Z}}_{s-1}\rangle=0\,.
\end{eqnarray}
The gauge transformations \p{gau-tr-brst-m} in components are as follows:
\be\lb{ga-tr-comp-m}
\delta|\hat \Phi_s\rangle=\hat L^+|\hat \Xi_{s-1}\rangle\,,\qquad
\delta|\hat{\mathcal{X}}_{s-2}\rangle=\hat L|\hat \Xi_{s-1}\rangle\,,\qquad
\delta|\hat{\mathcal{V}}_{s-1}\rangle={}-
\Big(\hat T_{\sf m}+i{\sf m}\sigma\hat\gamma\Big)\sigma|\hat \Xi_{s-1}\rangle\,,
\ee
\be
\delta|\hat{\mathcal{Z}}_{s-1}\rangle=L_{\sf m}|\hat \Xi_{s-1}\rangle\,.
\ee

Equations \p{E7-m}, \p{E8-m}, \p{E9-m} are a consequence of equations \p{E0-m}, \p{E4-m}, \p{E2-m} and \p{E6-m}.
More specifically:
\begin{itemize}
\item
Equation \p{E7-m} is obtained through the following sequence of steps: apply operator
$\hat T_{\sf m}+i{\sf m}\sigma\hat\gamma$ to equation \p{E2-m},
use commutators \p{TL-com-c}, apply equations \p{E0-m} and \p{E4-m}, and, finally, use commutators \p{L-alg-hat}.
\item
To obtain equation \p{E8-m}, we perform the following sequential steps:
apply operator $\hat T_{\sf m}$ to equation \p{E0-m}, and use relations \p{TL-com-c} and \p{Tm-alg-c},
as well as equations \p{E2-m} and \p{E6-m}.
\item
Equation \p{E9-m} is obtained through the following sequence of steps:
apply operator $\hat T_{\sf m}+2i{\sf m}\sigma\hat\gamma$ to equation \p{E4-m},
and use relation \p{TL-com-c} and \p{Tm-alg-c} along with equations \p{E2-m} and \p{E6-m}.
\end{itemize}
It is important to note that for the second and third cases listed,
the conditions \p{a-val} must be met: either $c=0$ as in (\ref{a-val}\,a) or $c={}-2s-1$ as in (\ref{a-val}\,b).

Equation \eqref{E6-m} is algebraic with respect to the vector $|\hat{\mathcal{Z}}_{s-1}\rangle$
and allows it to be expressed in terms of other vectors:
\begin{equation}\lb{E6-invers-m}
|\hat{\mathcal{Z}}_{s-1}\rangle={}-\mathcal{M}^{-1}
\Bigl\{
L^+|\hat{\mathcal{X}}_{s-2}\rangle+
\bigl(\hat T_{\sf m}+i{\sf m}\sigma\hat\gamma\bigr)\sigma|\hat{\mathcal{V}}_{s-1}\rangle
- L^{\prime}|\hat\Phi_{s}\rangle
\Bigr\}\,.
\end{equation}
Substituting \p{E6-invers-m} into equation \p{E2-m}, we obtain
\be\lb{E9-mm}
\Bigl(\hat L + \mathcal{K}\mathcal{M}^{-1}L^{\prime}\Bigr)|\hat\Phi_{s}\rangle -
\mathcal{K}\mathcal{M}^{-1}\Bigl(\hat T_{\sf m}+i{\sf m}\sigma\hat\gamma\Bigr)\sigma|\hat{\mathcal{V}}_{s-1}\rangle
-\Bigl(\hat L^+ +\mathcal{K}\mathcal{M}^{-1}L^+\Bigr)|\hat{\mathcal{X}}_{s-2}\rangle
=0\,.
\ee

As a result, the model of the massive half-integer spin particle under consideration
is described by vectors $|\hat\Phi_{s}\rangle$,
$|\hat{\mathcal{X}}_{s-2}\rangle$ and $|\hat{\mathcal{V}}_{s-1}\rangle$, which satisfy
equations of motion \p{E0-m}, \p{E4-m} and \p{E9-mm}.
This system is also subject to the gauge symmetry \p{ga-tr-comp-m}.

\subsection{BRST Lagrangian}

The operator \p{Tm-def} is written as
\be
T_{\sf m}=T_0\ +\ \frac{i}{2}\,{\sf m}\sigma \left(\mathcal{K}-1\right)\hat\gamma \ -\ \frac{i}{2}\,{\sf m}\sigma \mathcal{U}\,.
\ee
Consequently, the operator \p{T-m-hat} has the following form:
\be
\hat T_{\sf m}=T_0\ + \ i{\sf m}\sigma \left(\hat{\mathcal{S}}+c+\frac12\right)\hat\gamma \ -\ \frac{i}{2}\,{\sf m}\sigma \mathcal{U}\,.
\ee
Taking into account $\hat{\mathcal{S}}|\hat\Phi_{s}\rangle=s|\hat\Phi_{s}\rangle$,
$\hat{\mathcal{S}}|\hat{\mathcal{V}}_{s-1}\rangle=(s-1)|\hat{\mathcal{V}}_{s-1}\rangle$,
$\hat{\mathcal{S}}|\hat{\mathcal{X}}_{s-2}\rangle=(s-2)|\hat{\mathcal{X}}_{s-2}\rangle$
and
$\mathcal{U}|\hat\Phi_{s}\rangle=\mathcal{U}|\hat{\mathcal{V}}_{s-1}\rangle=\mathcal{U}|\hat{\mathcal{X}}_{s-2}\rangle=0$
and using \p{conv-L} we obtain that equations  \p{E0-m}, \p{E4-m} and \p{E9-mm} take the form
($p=s-1/2$):
\begin{eqnarray}
\label{E0-exp}
&&
T\,|\hat\Phi_{s}\rangle \ +\
\Big\{L^+ + L^{\prime +}\Big\}\sigma|\hat{\mathcal{V}}_{s-1}\rangle =0\,,
\\ [6pt]
\label{E4-exp}
&&
T\,|\hat{\mathcal{X}}_{s-2}\rangle \ + \
\Big\{L + L^{\prime }\Big\}\sigma|\hat{\mathcal{V}}_{s-1}\rangle
=0\,,
\\ [6pt]
\nonumber
&&
\mathcal{K}\mathcal{M}^{-1}
T\,\sigma|\hat{\mathcal{V}}_{s-1}\rangle \ -\
\Big\{ L + \big(1+\mathcal{K}\mathcal{M}^{-1}\big)L^{\prime}\Big\}|\hat\Phi_{s}\rangle \ + \qquad\qquad
\\ [6pt]
\label{E9-exp}
&&
\hspace{7cm} +\ \Big\{\big(1 +\mathcal{K}\mathcal{M}^{-1}\big)L^+ + L^{\prime +}\Big\}|\hat{\mathcal{X}}_{s-2}\rangle
=0\,,\qquad
\end{eqnarray}
where
\be\lb{T-def}
T\ =\ T_0 +  i{\sf m}\sigma \left(p+c+1\right)\hat\gamma \, .
\ee
In this case, the variations \p{ga-tr-comp-m} take the form:
\be\lb{ga-tr-comp-m1}
\delta|\hat \Phi_s\rangle=\big(L^+ + L^{\prime +}\big)|\hat \Xi_{s-1}\rangle\,,\qquad
\delta|\hat{\mathcal{X}}_{s-2}\rangle=\big(L + L^{\prime}\big)|\hat \Xi_{s-1}\rangle\,,\qquad
\delta|\hat{\mathcal{V}}_{s-1}\rangle={}-
T\sigma|\hat \Xi_{s-1}\rangle\,,
\ee

Taking into account \p{L-prime} and using
\be
\mathcal{K}\mathcal{M}^{-1}\, |\mathcal{Y}_{k+\frac12}\rangle =
\frac{2k+3}{(k+1)^2}\,|\mathcal{Y}_{k+\frac12}\rangle\,,\qquad
\big(1+\mathcal{K}\mathcal{M}^{-1}\big) |\mathcal{Y}_{k+\frac12}\rangle =
\left(\frac{k+2}{k+1}\right)^2\,|\mathcal{Y}_{k+\frac12}\rangle
\ee
for any vector $|\mathcal{Y}_{k+\frac12}\rangle$, we rewrite equations \p{E0-exp}, \p{E4-exp} and \p{E9-exp} as
\begin{eqnarray}
\!\!\!&\!\!\!&\!\!\!
T\,|\Phi_{\frac12}\rangle  +
{\sf m}\sigma \sqrt{p+2}\,|{\mathcal{V}}_{\frac12}\rangle =0\,,
\nonumber
\\ [6pt]
\!\!\!&\!\!\!&\!\!\!
T\,|\Phi_{k+\frac12}\rangle  +
L^+ \sigma|{\mathcal{V}}_{k-\frac12}\rangle  +
{\sf m}\sigma \sqrt{p+k+2}\,|{\mathcal{V}}_{k+\frac12}\rangle =0\,,\quad 0<k<p\,,\qquad\qquad
\nonumber
\\ [6pt]
\!\!\!&\!\!\!&\!\!\!
T\,|\Phi_{p+\frac12}\rangle  +
L^+ \sigma|{\mathcal{V}}_{p-\frac12}\rangle =0 \,;
\label{E0-comp}
\end{eqnarray}

\be
\label{E4-comp}
\!\!\!\!\! T\,|{\mathcal{X}}_{k+\frac12}\rangle +
L \sigma|{\mathcal{V}}_{k+\frac32}\rangle  +
{\sf m}\sigma (p-k-1)\sqrt{p+k+3}\,|{\mathcal{V}}_{k+\frac12}\rangle =0\,,\quad 0\leq k\leq p-2\,;\qquad\qquad
\ee

\begin{eqnarray}
\nonumber
\!\!\!&\!\!\!&\!\!\!
3\,
T\,\sigma|{\mathcal{V}}_{\frac12}\rangle -
L\, |\Phi_{\frac32}\rangle - 4{\sf m}p \sqrt{p+2}\,|\Phi_{\frac12}\rangle + {\sf m} \sqrt{p+3}\,|{\mathcal{X}}_{\frac12}\rangle=0\,,
\\ [6pt]
\nonumber
\!\!\!\!\!\!\!\!&\!\!\!\!\!\!&\!\!\!\!\!\!
\frac{2k+3}{(k+1)^2}\,
T\,\sigma|{\mathcal{V}}_{k+\frac12}\rangle -
L \,|\Phi_{k+\frac32}\rangle - {\sf m} \left(\frac{k+2}{k+1} \right)^2(p-k)\sqrt{p+k+2}\,|\Phi_{k+\frac12}\rangle + \qquad\qquad
\\ [6pt]
\nonumber
\!\!\!&\!\!\!&\!\!\!
\hspace{2cm} + \left(\frac{k+2}{k+1} \right)^2 L^+ \,|{\mathcal{X}}_{k-\frac12}\rangle
+ {\sf m} \sqrt{p+k+3}\,|{\mathcal{X}}_{k+\frac12}\rangle
=0\,,\quad 0< k< p-1\,,\qquad
\\ [6pt]
\nonumber
\!\!\!&\!\!\!&\!\!\!
\frac{2p+1}{p^2}\,
T\,\sigma|{\mathcal{V}}_{p-\frac12}\rangle -
L \,|\Phi_{p+\frac12}\rangle - {\sf m} \left(\frac{p+1}{p} \right)^2 \sqrt{2p+1}\,|\Phi_{p-\frac12}\rangle + \qquad\qquad
\\ [6pt]
\label{E9-comp}
\!\!\!&\!\!\!&\!\!\!
\hspace{9cm} + \left(\frac{p+1}{p} \right)^2 L^+ \,|{\mathcal{X}}_{p-\frac32}\rangle
=0\,.\qquad
\end{eqnarray}

The Lagrangian, for which equations \p{E0-comp}, \p{E4-comp} and \p{E9-comp} are the equations of motion, has the following elegant form:
\begin{eqnarray}
\mathcal{L} & = & \sigma\sum^{p}_{k=0}\,B_p(k)\,
\langle\bar\Phi_{k+\frac12}| \,T\, |\Phi_{k+\frac12}\rangle
\nonumber
\\ [6pt]
&&{}
- \sigma\sum^{p-1}_{k=0}\,B_p(k+1)\, \frac{2k+3}{(k+1)^2}\,
\langle\bar{\mathcal{V}}_{k+\frac12}| \,
T\,|{\mathcal{V}}_{k+\frac12}\rangle \ - \
\sigma\sum^{p-2}_{k=0}\,B_p(k+2)\,(k+3)^2
\langle\bar{\mathcal{X}}_{k+\frac12}| \, T\,|{\mathcal{X}}_{k+\frac12}\rangle
\nonumber
\\ [6pt]
&&
{}+
\sum^{p}_{k=1}\,B_p(k)\, \Big(
\langle\bar\Phi_{k+\frac12}| L^+|{\mathcal{V}}_{k-\frac12}\rangle  +
\langle\bar{\mathcal{V}}_{k-\frac12}|L |\Phi_{k+\frac12}\rangle\Big)
\nonumber
\\ [6pt]
&&
{}+
{\sf m}\sum^{p-1}_{k=0}\,B_p(k)\, \sqrt{p+k+2}\, \Big(
\langle\bar\Phi_{k+\frac12}| {\mathcal{V}}_{k+\frac12}\rangle  +
\langle\bar{\mathcal{V}}_{k+\frac12}|\Phi_{k+\frac12}\rangle\Big)
\nonumber
\\ [6pt]
&&
{}-
\sum^{p-1}_{k=1}\,B_p(k+1)\,(k+2)^2\, \Big(
\langle\bar{\mathcal{V}}_{k+\frac12}| L^+|{\mathcal{X}}_{k-\frac12}\rangle  +
\langle\bar{\mathcal{X}}_{k-\frac12}| L |{\mathcal{V}}_{k+\frac12}\rangle\Big)
\nonumber
\\ [6pt]
&&
{}-
{\sf m}\sum^{p-2}_{k=0}\,B_p(k+1)\, \sqrt{p+k+3}\, \Big(
\langle\bar{\mathcal{V}}_{k+\frac12}| {\mathcal{X}}_{k+\frac12}\rangle  +
\langle\bar{\mathcal{X}}_{k+\frac12}|{\mathcal{V}}_{k+\frac12}\rangle\Big)
\,,
\label{L-m}
\end{eqnarray}
where we introduce the coefficient $B_p(k)$ defined by
\be
B_p(k)=(p-k)!\left(\frac{p+1}{k+1} \right)^2\,.
\ee

Unlike the Lagrangian \p{L-m}, the standard field Lagrangian has a rather complex form;
therefore, we shall not present it here.
Its derivation, however, is straightforward,
following the application of expansions for the vectors
$|\Phi_{k+\frac12}\rangle$, $|{\mathcal{X}}_{k+\frac12}\rangle$, $|{\mathcal{V}}_{k+\frac12}\rangle$
(see \p{Phi} and \p{2-vect}) and the evaluation of vacuum expectation values.
It should be noted that the field Lagrangian does not depend on the operator $\sigma$,
given that the operator $T$ is proportional to sigma (see \p{T0-def} and \p{T-def}) and
the relation $\sigma^2=1$ holds (see \p{sig-2}).

It is worth noting an important distinction here from the massless case.
In the massive case, the kinetic terms include an operator $T$ that contains the mass term
$\sim {\sf m}\sigma \hat\gamma$ (see \p{T-def}).
This mass term is diagonal in the space of 2-component quantities.
Consequently, the terms in the Lagrangian involving fields with index $(+)$
(see the expressions  \p{Phi} and \p{2-vect}) do not decouple from those involving fields with index $(-)$,
unlike in the massless case.

\subsection{Field contents}

As a test of the correctness of the obtained theory,
we will find physical fields on the mass shell.
It turns out that this procedure is even simpler than in the case of integer spins.

Taking into account expansions \p{Psi-s-m} and \p{decomp-X-m},
the first variation $\delta|\hat \Phi_s\rangle=\big(L^+ + L^{\prime +}\big)|\hat \Xi_{s-1}\rangle$
in \p{ga-tr-comp-m1} can be written in the following component form:
\begin{eqnarray}
&&
\delta\,|\Phi_{\frac12}\rangle  =
{\sf m}\sqrt{p+2}\,|\Xi_{\frac12}\rangle \,,
\nonumber
\\ [6pt]
&&
\delta\,|\Phi_{k+\frac12}\rangle  =
L^+ |\Xi_{k-\frac12}\rangle  +
{\sf m}\sqrt{p+k+2}\,|\Xi_{k+\frac12}\rangle \,,\quad 0<k<p\,,
\nonumber
\\ [6pt]
&&
\delta\,|\Phi_{p+\frac12}\rangle  =
L^+ |\Xi_{p-\frac12}\rangle  \,.
\label{var-Phi-c}
\end{eqnarray}
It is evident that, in the massive case under consideration, we can impose the gauge
\be\label{gauge-Phi-m}
|\Phi_{k+\frac12}\rangle  =0\,,\qquad 0\leq k\leq p\,{-}1\,,
\ee
which completely fixes the gauge freedom in the system under consideration.
In other words, states $|\Phi_{k+\frac12}\rangle$, $0\leq k\leq p-1$ are St\"{u}ckelberg states.

Now, it follows directly from the equations \p{E0-comp} in the gauge \p{gauge-Phi-m}
that all components appearing in $|\hat{\mathcal{V}}_{s-1}\rangle$ are equal to zero:
\be\label{V-m-0}
|{\mathcal{V}}_{k+\frac12}\rangle=0\,,\qquad  0\leq k\leq p\,{-}1\,.
\ee
Furthermore, in gauge \p{gauge-Phi-m}, the last equation in \p{E0-comp} yields equation
\be\lb{Phi-T-0}
T\,|\Phi_{p+\frac12}\rangle=0\,.
\ee

Next, let us consider equations \p{E9-comp}.
When gauge conditions \p{gauge-Phi-m} and conditions \p{V-m-0} are satisfied,
we immediately obtain the following conditions from equations \p{E9-comp}:
\be\lb{X-m-0}
|{\mathcal{X}}_{k+\frac12}\rangle =0\,,\qquad 0\leq k\leq p\,{-}2\,,
\ee
Furthermore, the last equation in \p{E9-comp} gives the equation
\be\lb{Phi-L-0}
L \,|\Phi_{p+\frac12}\rangle=0 \,.
\ee

Thus, the mass shell is described by a single 2-component vector $|\Phi_{p+\frac12}\rangle=|\Phi_{s}\rangle$,
which obeys equations \p{Phi-T-0} and \p{Phi-L-0}.
But equation \p{Phi-L-0} is the same as equation \p{L-eq},
and equation \p{Phi-T-0} is exactly equation \p{Tm-eq} when $c=0$.
The case $c=-2s-1$ corresponds to the substitution
${\sf m}\to{}-{\sf m}$ in the operator $T$ defined in \p{T-def}.
This substitution ${\sf m}\to{}-{\sf m}$ in the operator $T_{\sf m}$,
defined in \p{Tm-def} and present in equation \p{Tm-eq},
leads to the same equations \p{eq-phi} and \p{eq-chi} for the mass shell.
That is, cases (\ref{a-val}\,a) and (\ref{a-val}\,b) are equivalent in the considered case of flat space.

As a result, the constructed model describes a massive particle of half-integer spin $s=p+\frac12$ on the mass shell.

In conclusion, we describe the set of field states that participate
in our description of massive states of arbitrary half-integer spin.

In the BFV-BRST approach we employ, the gauge formulation for a massive particle of half-integer spin
$s=p+\frac12$ uses the quartet of generalized 2-component vectors
$|\hat\Phi_{s}\rangle$, $|\hat{\mathcal{Z}}_{s-1}\rangle$, $|\hat{\mathcal{X}}_{s-2}\rangle$, $|\hat{\mathcal{V}}_{s-1}\rangle$,
containing $p+1$, $p$, $p-1$, and $p$ vectors, respectively.

The states collected in the vector $|\hat{\mathcal{Z}}_{s-1}\rangle$
are BRST-auxiliary states and are algebraically eliminated from the equations of motion.

The states contained in vectors
$|\hat\Phi_{s}\rangle$, $|\hat{\mathcal{X}}_{s-2}\rangle$, $|\hat{\mathcal{V}}_{s-1}\rangle$
can be combined into a single vector.
In this combination, states $|\hat{\mathcal{X}}_{s-2}\rangle$ and $|\hat{\mathcal{V}}_{s-1}\rangle$
are trace and $\gamma$-trace states, respectively,
while the states in vector $|\hat\Phi_{s}\rangle$ are traceless and $\gamma$-traceless states.

The states $|\Phi_{\frac12}\rangle$, $|\Phi_{\frac32}\rangle$, $\ldots$, $|\Phi_{p-\frac32}\rangle$, $|\Phi_{p-\frac12}\rangle$
in the vector $|\hat\Phi_{s}\rangle$ are pure-gauge St\"{u}ckelberg states and are eliminated by gauge fixing.
In this process, the fields $|\hat{\mathcal{X}}_{s-2}\rangle$ and $|\hat{\mathcal{V}}_{s-1}\rangle$ are set to zero.

The physical states are described by the single field $|\Phi_{s}\rangle=|\Phi_{p+\frac12}\rangle$,
which is subject to the requisite equations of motion.

The complete structure of the fields used is as follows:
\be
\begin{array}{lcl}
|\hat\Phi_{s}\rangle\ : &&  \Big\{ |\Phi_{p+\frac12}\rangle \,,
\underbrace{|\Phi_{p-\frac12}\rangle \,,|\Phi_{p-\frac32}\rangle \,,\
\ldots\,, \ |\Phi_{\frac32}\rangle \,, |\Phi_{\frac12}\rangle }_{\mbox{St\"{u}ckelberg gauge states}} \Big\}\,, \\ [8pt]
|\hat{\mathcal{Z}}_{s-1}\rangle \ : &&  \Big\{
\underbrace{|{\mathcal{Z}}_{p-\frac12}\rangle \,, |{\mathcal{Z}}_{p-\frac32}\rangle \,,\
\ldots\,, \
|{\mathcal{Z}}_{\frac32}\rangle \,, |{\mathcal{Z}}_{\frac12}\rangle  }_{\mbox{BRST auxiliary states}} \Big\}\,,  \\ [8pt]
|\hat{\mathcal{X}}_{s-2}\rangle \ : &&  \Big\{
\underbrace{|{\mathcal{X}}_{p-\frac32}\rangle \,, |{\mathcal{X}}_{p-\frac52}\rangle  \,,\
\ldots\,, \ |{\mathcal{X}}_{\frac32}\rangle \,, |{\mathcal{X}}_{\frac12}\rangle
 }_{\mbox{auxiliary trace states}}   \Big\}  \\ [8pt]
|\hat{\mathcal{V}}_{s-1}\rangle \ : &&  \Big\{
\underbrace{|{\mathcal{V}}_{p-\frac12}\rangle \,, |{\mathcal{V}}_{p-\frac32}\rangle  \,,\
\ldots\,, \ |{\mathcal{V}}_{\frac32}\rangle \,, |{\mathcal{V}}_{\frac12}\rangle
 }_{\mbox{auxiliary $\gamma$-trace states}}   \Big\}
\end{array}
\ee
Each of the states in this scheme is a two-component vector and has a structure represented by expression \p{Phi} or expressions \p{b2-vect}.
These two components of an arbitrary vector $|{\mathcal{Y}}_{s}\rangle$, $s=p+\frac{1}{2}$ define irreducible spin-tensors: one with $p+1$ undotted two-component spinor indices and $p$ dotted indices, while the second has $p$ undotted two-component indices and $p+1$ dotted indices.

It should be noted that for massive fields with integer spin, the BFV-BRST description is the triplet formulation \cite{BFK}. As we can see, the BFV-BRST Lagrangian formulation of massive fields with half-integer spin is a quartet. The additional states and their corresponding fields are the $\gamma$-trace vectors
$|\hat{\mathcal{V}}_{p-1/2}\rangle = \big(|{\mathcal{V}}_{\frac12}\rangle
\,, |{\mathcal{V}}_{\frac32}\rangle \,,
\ldots\,,   |{\mathcal{V}}_{p-\frac32}\rangle  \,,
|{\mathcal{V}}_{p-\frac12}\rangle   \big)$.

\section{Summary}

In this paper, we have developed a unified procedure for constructing a Lagrangian formulation for four-dimensional massless and massive fields with higher half-integer spins within the framework of the BFV-BRST approach to higher-spin theory.

\vspace{0.5cm}

Let us highlight the key aspects of the approach under consideration.
\begin{itemize}
\item
We draw attention to the fact that in four-dimensions it is much more convenient for the description of higher spins to use the fields with two-component dotted and undotted Weyl indices instead of vector indices \cite{Buchbinder:2015kca}.
\item
The Lorentz properties of fields, defined by the corresponding vectors in Fock space, are determined by creation and annihilation operators with two-component Weyl indices.
These vectors satisfy the following properties:
\begin{itemize}
\item
The Fock space vectors employed are two-component objects, each component of which describes the Weyl projections of the spin-tensor quantity in the $4d$  spacetime.
\item
Each component of any vector in Fock space is described by an irreducible Lorentz spin-tensor, including the vectors extended by ghost variables in accordance with the BFV construction.
\item
Thus, all the states considered here describe exactly one given spin. The BRST charge, gauge transformations, equations of motion and the Lagrangian are constructed in terms of these vectors.
\item
In the massless case, where the constraint algebra is a first-class one, the gauge invariant Lagrangian is completely formulated only in term of the above extended vectors.
\end{itemize}
\item
In the massive case, where the constraint algebra is a second-class one, the conversion procedure that transforms this algebra into a first-class one, is carried out by introducing a pair of additional bosonic variables. As a result, the algebra of constraint operators became closed in terms of commutators, which is typical for gauge systems.
\item
In the BFV-BRST formulation under consideration, the arbitrary given spin vector in the extended Fock space with additional bosonic ghost variables, contains a quartet of component vectors,
which are independent of these ghost variables.
One of these vectors is the BRST auxiliary field and is eliminated algebraically from the BRST equation of motion.
\item
The remaining three vectors $|\Phi_{s}\rangle$, $|{\mathcal{V}}_{s-1}\rangle$, $|{\mathcal{X}}_{s-2}\rangle$ in massless case
or $|\hat\Phi_{s}\rangle\, =\, \Big(|\Phi_{s}\rangle,|\Phi_{s-1}\rangle,\allowbreak\ldots,\allowbreak |\Phi_{1}\rangle,|\Phi_{0}\rangle\Big)$,
$|\hat{\mathcal{V}}_{s-1}\rangle\, =\, \Big(|\mathcal{V}_{s-1}\rangle,|\mathcal{V}_{s-2}\rangle,\allowbreak\ldots,\allowbreak |\mathcal{V}_{1}\rangle,|\mathcal{V}_{0}\rangle\Big)$,
$|\hat{\mathcal{X}}_{s-2}\rangle\, =\, \Big(|\mathcal{X}_{s-2}\rangle,|\mathcal{X}_{s-3}\rangle,\allowbreak\ldots,\allowbreak |\mathcal{X}_{1}\rangle,|\mathcal{X}_{0}\rangle\Big)$ in massive case describe:
\begin{itemize}
\item
fields with helicities $\pm s$, $\pm (s-1)$, and $\pm (s-2)$ respectively in the massless case;
\item
fields with the set of spins within ranges $0\,{\leq}\,s\,{\leq}\,p$, $0\,{\leq}\,s\,{\leq}\,p-1$, and $0\,{\leq}\,s\,{\leq}\,p-2$
respectively in the massive case.
\end{itemize}
The vectors $|\hat\Phi_{s}\rangle$, $|\hat{\mathcal{V}}_{s-1}\rangle$, $|\hat{\mathcal{X}}_{s-2}\rangle$ with a fixed $s$
(or $|\Phi_{s}\rangle$, $|{\mathcal{V}}_{s-1}\rangle$, $|{\mathcal{X}}_{s-2}\rangle$ in massless case)
can be combined into vectors, in which $|\hat{\mathcal{V}}_{s-1}\rangle$ and $|\hat{\mathcal{X}}_{s-2}\rangle$ describe the $\gamma$-trace and trace parts, respectively, while $|\hat\Phi_{s}\rangle$ describes $\gamma$-traceless and traceless fields.
\item
In the massive case, the vectors $\Big(|\Phi_{s-1}\rangle,|\Phi_{s-2}\rangle,\allowbreak\ldots,\allowbreak |\Phi_{1}\rangle,|\Phi_{0}\rangle\Big)$ are eliminated via gauge symmetry and are of the St\"{u}ckelberg type.
All states in $|\hat{\mathcal{V}}_{s-1}\rangle$ and $|\hat{\mathcal{X}}_{s-2}\rangle$ are auxiliary and are eliminated algebraically using the equations of motion.
Physical states are described by the vector $|\Phi_{s}\rangle$.
\item
The general equations of motion derived above yield the correct on-shell condition both for massless and for massive half-integer spin fields.
\end{itemize}

The theory developed can serve as a necessary ingredient for studying  free half-integer higher spin fields in $4d$ (A)dS spaces, including partially massless  fields, and constructing their interaction vertices. We plan to consider all these issues in forthcoming works.


\end{document}